\documentclass{iopjournal}

\usepackage{amsmath, amssymb, amsthm}
\usepackage{subcaption} 
\usepackage{float}
\usepackage[export]{adjustbox}
\usepackage{booktabs}
\usepackage[normalem]{ulem}

\begin{document}

\articletype{Paper} 

\title{Synergistic Effects of Neoclassical Dynamics and Pitch-Angle
Scattering on Runaway Electron Avalanche}

% ===== 修改后的作者行 =====
\author{%
  Qihang Li\textsuperscript{1}\orcid{0009-0007-7742-5364}, %
  Yiwei Deng\textsuperscript{1}\orcid{0009-0004-0151-6866}, %
  Zhaoke Yu\textsuperscript{2}\orcid{0009-0004-0175-3968}, %
  Rongbin Zhu\textsuperscript{3}\orcid{0009-0009-7388-9836}, %
  Ziheng Zhou\textsuperscript{1}\orcid{0009-0001-4093-3302}, %
  Chang Liu\textsuperscript{1,*}\orcid{0000-0002-6747-955X} %
  and Feng Wang\textsuperscript{2}\orcid{0000-0002-6694-3250}%
}

\affil{$^1$State Laboratory of Nuclear Physics and Technology, School of Physics, Peking University, Beijing, China}

\affil{$^2$School of Physics, Dalian University of Technology, Dalian, China}

\affil{$^3$Beijing Key Laboratory of Space Environment Exploration, National Space Science Center, Chinese Academy of Sciences, Beijing, China}

\affil{$^*$Author to whom any correspondence should be addressed.}

\email{changliu@pku.edu.cn}


\begin{abstract}

The exponential growth of high-energy runaway electron populations during disruption events poses a significant challenge to the safe operation of tokamak fusion reactors. Accurate prediction of this avalanche multiplication process is therefore crucial for reliable disruption modeling. In this work, we present a self-consistent calculation of the avalanche growth rate by solving the bounce-averaged kinetic equation, incorporating the combined effects of collisional pitch-angle scattering and particle trapping. The resulting growth rates are validated against the kinetic simulation codes DREAM and PTC, showing excellent agreement across a wide range of aspect ratios, which is a clear improvement over previous approximate models. More specifically, our formulation extends the original theoretical framework to realistic tokamak configurations with finite effective charge $Z_{\mathrm{eff}}$ and low aspect ratio. We develop a new method to describe RE avalanche growth at arbitrary aspect ratios. Synergistic effects with partial screening by high-Z impurity nuclei are also included. Furthermore, the trapped fraction of runaway electrons is calculated using kinetic simulation results, which supports the main conclusions of the study and provides a foundation for future investigations of instability excitation associated with trapped runaway electrons.
\end{abstract}

\section{Introduction}
Runaway electrons (REs) pose a major threat to the safe operation of tokamaks\cite{breizman_physics_2019}. During disruption events in ITER and other high-current fusion devices, a large population of secondary REs can be produced through knock-on collisions (RE avalanche)\cite{Rosenbluth1997,Sokolov1979}, which can be initialized by a small seed RE population generated by mechanisms including the Dreicer mechanism\cite{Dreicer1960}, the hot-tail mechanism\cite{Smith2008}, and radiation-induced effects in the presence of tritium\cite{Vallhagen2020}. The resulting RE beams with MA-level current pose significant risks to the first wall and blanket\cite{Hender2007,boozer_pivotal_2018,Cai2025EHL2,Li2025ToroidalTorque}. Hence, accurate quantification of secondary generation is vital for modeling REs and assessing mitigation efficacy and, ultimately, device safety.

The RE avalanche mechanism has been extensively investigated both theoretically and experimentally. The seminal work of Rosenbluth and Putvinski derived the avalanche growth rate using an asymptotic analysis of the bounce-averaged kinetic equation under the large-aspect-ratio approximation \cite{Rosenbluth1997}.Chiu et al. subsequently made an important initial attempt to extend the Rosenbluth–Putvinski framework to finite inverse aspect ratios by restoring the magnetic-field-strength dependence in the pitch-angle scattering term \cite{Chiu1998}. However, experimentally observed RE growth rates have consistently shown discrepancies with this theoretical prediction \cite{Hollmann2011,Granetz2014}. To address these discrepancies, several extended models have been proposed incorporating additional RE loss mechanisms, such as synchrotron radiation losses\cite{stahl_effective_2015,PhysRevLett.114.155001} and pitch-angle scattering due to self-excited waves\cite{liu_role_2018}. Most of these models primarily improve agreement in regimes where the electric field $E$ is close to the threshold $E_c$ for RE growth, since kinetic effects acting on highly relativistic electrons, such as radiation back-reaction and wave-particle interactions, become important in this regime. In contrast, for scenarios with $E \gg E_c$, which are more relevant to the current quench phase in tokamak disruptions, avalanche growth is determined by the behavior of lower-energy, weakly relativistic electrons, for which classical and neoclassical transport processes remain the dominant physics.

%\textcolor{red}{Moreover, although Chiu \textit{et al.}\cite{Chiu1998} proposed an initial neoclassical correction to the Rosenbluth--Putvinski formulation, this correction was not subsequently  developed further into a more comprehensive finite-aspect-ratio treatment.}

Neoclassical effects on RE avalanches have received relatively limited attention, mainly because most REs are generated near the magnetic axis, where the inductive electric field is strongest. However, recent experiments and simulations have shown that off-axis RE currents can drive MHD and kinetic instabilities \cite{reux_demonstration_2021,Liu2023,Yang2024}, which can substantially modify the RE spatial profile. This picture is supported by observations of synchrotron radiation patterns in tokamaks, which clearly indicate the presence of a significant population of trapped REs \cite{Zhang2021}. The influence of neoclassical effects on RE avalanche growth was already noted in \cite{Rosenbluth1997,Chiu1998} and subsequent studies, which argued that because trapped electrons are not efficiently accelerated by the electric field, the avalanche growth rate should be reduced by a factor depending on the local inverse aspect ratio $\epsilon$. Eriksson et al.\cite{eriksson2003} used the numerical code ARENA to obtain an avalanche growth-rate formula in the $Z_{\mathrm{eff}}=-1$ limit, which accurately describes RE avalanche growth at relatively small $\epsilon$. Our treatment at larger $\epsilon$ draws on several aspects of their approach. Nilsson et al.\cite{Nilsson2015} subsequently made a valuable attempt to extend the work of Eriksson et al. by describing the trapped--passing boundary more explicitly and validating the extension with the LUKE code. However, these modifications remain applicable only within a restricted parameter range and do not provide a comprehensive avalanche growth model.

In this paper, we present a self-consistent calculation of neoclassical effects on RE avalanche growth for arbitrary aspect ratios. The dominant role of pitch-angle scattering in the electron distribution is treated consistently with trapping effects, thereby clarifying the discrepancy between the models in \cite{Rosenbluth1997} and \cite{eriksson2003,Nilsson2015}.Our formulation provides a more accurate treatment of the combined effects of pitch-angle scattering and particle trapping at high effective charge $Z_{\mathrm{eff}}$ and lower aspect ratios. In addition, we rederive the effective trapped-particle fraction for avalanche growth at arbitrary $\epsilon$, addressing limitations in previous trapped-particle estimates.The resulting avalanche-rate expression, validated against kinetic simulations with DREAM \cite{Hoppe2021} and Monte Carlo simulations with PTC \cite{Wang2021}, yields significant corrections ($>10\%$) even at $\epsilon = 0.1$ relative to \cite{Rosenbluth1997}. This new formulation provides an efficient yet accurate description of RE avalanche growth suitable for fluid-based disruption simulations and mitigation studies, which are particularly relevant for high-current spherical tokamaks such as EHL-2 and STEP. Moreover, the improved trapped-particle model helps explain previous experimental observations of a substantial trapped RE population.

The remainder of this paper is organized as follows. Section 2 presents our revised Fokker-Planck equation and derives a new avalanche formula incorporating finite aspect ratio effects. Section 3 details the simulation-based verification using the kinetic code DREAM and the Monte Carlo code PTC, together with an analysis of the enhanced trapped RE population driven by neoclassical effects. Finally, the conclusions are summarized at the end of the paper.

\section{Theory}

The distribution function $f$ of REs in a fully ionized plasma, with a constant electric field $\mathbf{E}$ parallel to the magnetic field $\mathbf{B}$, satisfies the relativistic Fokker-Planck equation.
\begin{equation}
    \frac{\partial f}{\partial t}
    + q_{\mathrm e}E_\parallel
    \left.\frac{\partial f}{\partial p_\parallel}\right|_{p_\perp}
    = C(f)+S,
\end{equation}

The distribution function is expressed in the constants-of-motion (CoM) space $(p,\lambda)$. Here, $C(f)$ denotes the relativistic collision operator, and $S$ represents the avalanche source of REs that determines the number of secondary electrons, for which we employ a simplified model based on the leading term in M{\o}ller scattering \cite{Rosenbluth1997}.
\begin{equation}
    C(f)=\frac{1}{\tau p^2}\left[\frac{\partial}{\partial p}(1+p^2)f + \frac{Z+1}{2}\frac{\sqrt{1+p^2}}{p} \sqrt{1-\lambda b(\theta)}\frac{\partial}{\partial \lambda}\frac{\lambda \sqrt{1-\lambda b(\theta)}}{b(\theta)}\frac{\partial f}{\partial \lambda}\right],
\end{equation}
\begin{equation}
    S = \frac{n_{\text{r}} \delta (\lambda - \lambda_2) \sqrt{1 - \lambda b}}{\tau \ln \Lambda} \frac{1}{p^2} \frac{\partial}{\partial p} \left( \frac{1}{1 - \sqrt{1 + p^2}} \right).
\end{equation}

where the following dimensionless variables are used:
\begin{equation}
    p=\frac{\gamma v}{c},\lambda=\frac{p_\perp^2}{p^2}\frac{1}{b(\theta)},b(\theta)=\frac{B(\theta)}{B_\text{max}}, \tau=\frac{m_0^2c^3}{4\pi n_e e^4\ln\Lambda}.
\nonumber
\end{equation}

By applying the bounce-averaging operation $\oint\frac{\mathrm{d}l_\parallel}{v_\parallel}\propto\oint\frac{\mathrm{d}\theta/2\pi}{\sqrt{1-\lambda b(\theta)}}$ ($\theta$ is the poloidal angle), the equation reduces to \cite{Rosenbluth1997}:
\begin{align}
    &\frac{eE_\parallel}{m_0c}\left(\frac{1}{p^2}\frac{\partial}{\partial p}p^2-\frac{2}{p}\frac{\partial}{\partial \lambda}\lambda\right)f\oint\sigma\frac{\mathrm{d}\theta}{2\pi} \nonumber\\
    &=\frac{1}{\tau}\left[\frac{1}{p^2}\frac{\partial}{\partial p}(p^2+1)f\oint\frac{\mathrm{d}\theta/2\pi}{\sqrt{1-\lambda b(\theta)}} \right.
\nonumber\\ % 
    & \left. +\frac{2(Z+1)}{p^3}\sqrt{1+p^2}\frac{\partial}{\partial\lambda}\lambda\oint\frac{\sqrt{1-\lambda b(\theta)}\mathrm{d}\theta}{2\pi b(\theta)}\frac{\partial f}{\partial \lambda}\right. \nonumber\\ % .
    & \left.
+\oint \frac{\mathrm{d}\theta}{2\pi}\frac{n_{\text{r}} \delta (\lambda - \lambda_2) }{\ln \Lambda} \frac{1}{p^2} \frac{\partial}{\partial p} \left( \frac{1}{1 - \sqrt{1 + p^2}} \right)\right], \label{eq:f1_derivative}% <-- 在行首添加 \left.
\end{align}

Here, $\sigma$ characterizes the parallel velocity direction with respect to $\mathbf{E}$. $p_\perp$ denotes the momentum component perpendicular to the magnetic field, $Z$ is the effective ion charge of the background plasma, $\lambda$ represents the pitch angle, and $\lambda_2 = 2/(\sqrt{1+p^2}+1)/b$ corresponds to the pitch angle of secondary runaway electrons. Furthermore, $n_r$ is the RE density, $B_{\max}$ is the maximum magnetic field on the magnetic surface, and $m_0$ and $\ln\Lambda$ denote the electron rest mass and the Coulomb logarithm, respectively. Note that the bounce-averaged distribution $f$ is independent of $\theta$.
The pitch-angle scattering term in equation~(\ref{eq:f1_derivative}) includes a factor of $1/b(\theta)$, which was incorrectly omitted in Eq.~(2) of \cite{Rosenbluth1997}. Restoring this factor constituted the initial neoclassical correction introduced by Chiu \textit{et al.}\cite{Chiu1998}, providing a partial extension of the Rosenbluth--Putvinski result to finite-aspect-ratio regime.

This equation can be solved asymptotically under the assumption $E/E_c \gg 1$, where $E_c = m_0 c/e\tau$ denotes the critical electric field for RE generation\cite{connor_relativistic_1975}. The key to determining the avalanche growth rate is to resolve the behavior of the distribution function $f$ at the critical momentum $p_{\mathrm{crit}} = 1/\sqrt{E/E_c - 1}$, which characterizes the lower threshold for electrons to run away \cite{PhysRevLett.114.155001}.

In the limit $E/E_c \gg 1$, one has $p_\mathrm{crit} \ll 1$, so the pitch-angle scattering operator dominates the kinetic balance in Eq.~(\ref{eq:f1_derivative}). As a result, the zeroth-order solution $f_0$ satisfies $\partial f_0 / \partial \lambda = 0$. The first-order solution then satisfies
\begin{align}
    \frac{\partial f_1}{\partial \lambda} = 
    \left(\oint\sigma\frac{\mathrm{d}\theta}{2\pi}\left/\oint\frac{\sqrt{1-\lambda b(\theta)}\mathrm{d}\theta}{2\pi b(\theta)}\right.\right)\quad \times \frac{p^3}{\sqrt{1+p^2}}\frac{E_\parallel}{E_c}\frac{1}{2(Z+1)}\frac{\partial f_0}{\partial p}, \label{eq:first-order}
\end{align}

For trapped electrons ($\lambda>1$), 
$\oint\sigma\frac{\mathrm{d}\theta}{2\pi}=0$, implying that $f_1$ is constant with respect to $\lambda$. In principle, this constant should be determined by matching $f_1$ to the passing-electron solution at the trapped--passing boundary. To remain consistent with the Rosenbluth--Putvinski treatment and keep the derivation concise, we adopt the simplifying choice $f_1=0$.

The second-order terms of the kinetic equation before bounce-averaging are
\begin{align}
    &\frac{E_\parallel}{E_c}\sigma\sqrt{1-\lambda b(\theta)}\left(\frac{1}{p^2}\frac{\partial}{\partial p}p^2-\frac{2}{p}\frac{\partial}{\partial \lambda}\lambda\right)f_1 \nonumber\\
    &=\frac{1}{p^2}\frac{\partial}{\partial p}(1+p^2)f_0 + \frac{n_{\text{r}} \delta (\lambda - \lambda_2) \sqrt{1 - \lambda b}}{\ln \Lambda} \frac{1}{p^2} \frac{\partial}{\partial p} \left(\frac{1}{1 - \sqrt{1 + p^2}} \right).
\label{eq:second-order}
\end{align}

To solve this set of equations, one can integrate over $\lambda$ to eliminate the terms depending on pitch angle. Note that the upper integration limit of $\lambda$ depends on the local value of $b(\theta)$. To address this challenge, we employ a two-step averaging scheme by reordering the $\lambda$ integration and the bounce average: first integrating over $\lambda$, and then averaging over $\theta$:

\begin{equation}
    \oint\frac{\mathrm{d}\theta}{2\pi} {b(\theta)}\int_0^{1/b(\theta)}\frac{\mathrm{d}\lambda}{\sqrt{1-\lambda b(\theta)}}(\cdots).\nonumber
\end{equation}

By applying the aforementioned integration strategy to Eq.~(\ref{eq:second-order}) and performing integration by parts on $\int f_1 \,\mathrm{d}\lambda$, we can then substitute Eq.~(\ref{eq:first-order}) to obtain the equation for $f_0$:
\begin{align}
    &\frac{(E_\parallel/E_c)^2}{2(Z+1)}\frac{1}{p^2}\frac{\partial}{\partial p}\frac{p^5}{\sqrt{1+p^2}}\frac{\partial f_0}{\partial p} \nonumber\\
    &\times\int_0^1\left[\oint b(\theta)\frac{\mathrm{d}\theta}{2\pi}\left/\oint\frac{\sqrt{1-\lambda b(\theta)}\mathrm{d}\theta}{2\pi b(\theta)}\right.\right]\lambda\mathrm{d}\lambda \nonumber \\  
    &+\frac{2}{p^2}\frac{\partial}{\partial p}(1+p^2)f_0 =\frac{n_{\text{r}}}{p^2\ln \Lambda}\frac{\partial}{\partial p} \left( \frac{1}{\sqrt{1 + p^2}-1} \right), 
\end{align}

Then, by integrating over the momentum $p$ to infinity, we obtain
\begin{align}
\frac{2\gamma(\epsilon)(E/E_c)^2}{3(Z+1)} \frac{p^5}{\sqrt{1+p^2}} \frac{\partial f_0}{\partial p} + 2(1+p^2)f_0 = \frac{n_r}{\ln \Lambda} \left( \frac{1}{\sqrt{1+p^2}-1} - C \right).
\end{align}

The physical interpretation of this equation is as follows. The first term describes the particle flux driven by electric-field acceleration. It is consistent with the calculation in \cite{PhysRevLett.114.155001}, except for the inclusion of the neoclassical factor $\gamma(\epsilon)$, which accounts for the fact that the electric field acts only on passing particles. The second term represents collisional slowing down. The right-hand-side term accounts for the production of secondary runaway electrons (REs) and the associated flux toward higher energies, where the factor $C$ characterizes the net growth of the RE population.

\begin{align}
    \gamma(\epsilon) &= \frac{3}{4}\int_0^1\frac{\oint [b(\theta)/2\pi] \,\mathrm{d}\theta}{\oint [\sqrt{1-\lambda b(\theta)}/(2\pi b(\theta))] \,\mathrm{d}\theta}\lambda\mathrm{d}\lambda \label{eq:gammaex_exact} \\
    &\approx 
    \begin{cases} 
        1 - 1.463 \sqrt{\epsilon} + 0.200 \epsilon^{3/2} \\
        \quad {} + \epsilon^2 - 0.985 \epsilon^{5/2}, & \epsilon < 0.3 \\
        \frac{3}{8} \frac{(1 + \sqrt{\epsilon})^2 (2 \sqrt{\epsilon} - 2 - \ln\epsilon)}{\sqrt{1 - \epsilon^2}}, & \epsilon \geq 0.3 
    \end{cases} \label{eq:gammaex_approx}
\end{align}

\begin{figure}[h]
    \centering
    \includegraphics[width=0.65\linewidth]{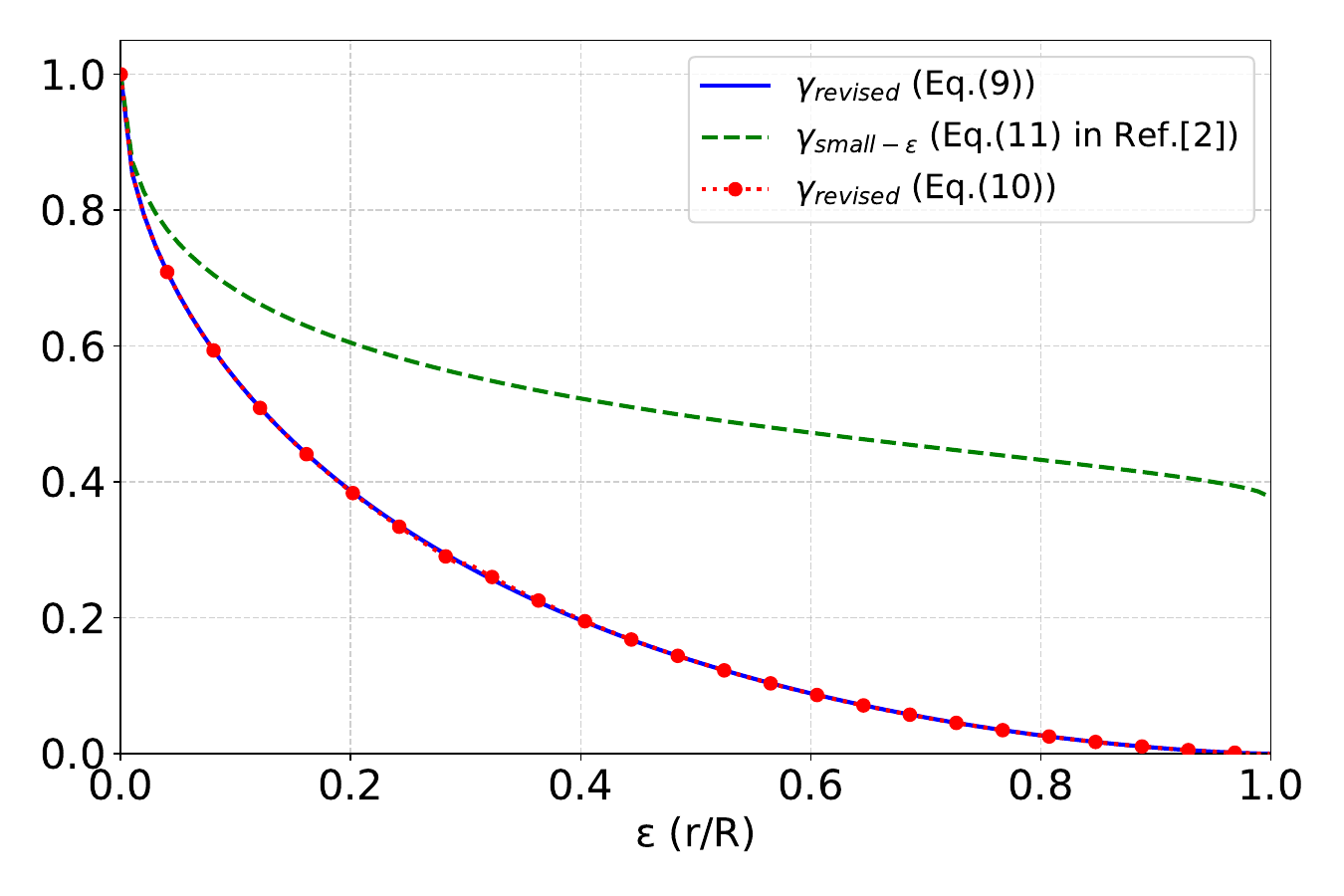}
    \caption{Comparison of neoclassical factors, small-$\epsilon$ asymptote factor(green dashed line) from Ref.\cite{Rosenbluth1997}, 
    revised factor Eq.~(\ref{eq:gammaex_exact}) (blue solid line) and aproximate fitting factor Eq.~(\ref{eq:gammaex_approx})(red dashed line)}
    \label{fig:Gamma-comparison}
\end{figure}

Here, the relative error of the approximate expressions for $\gamma(\epsilon)$ in Eq.~(\ref{eq:gammaex_approx}) remains below 1\% over the entire range of $\epsilon$, as shown in Fig.~\ref{fig:Gamma-comparison}. The leading-order result, $1.46\sqrt{\epsilon}$, is the well-known expression used to estimate the trapped-particle fraction in neoclassical transport calculations in the large-aspect-ratio limit. Compared with Eq.~(11) in \cite{Rosenbluth1997}, Eq.~(\ref{eq:gammaex_exact}) includes an additional factor $b(\theta)$ in both the numerator and denominator, revises the evaluation of $\gamma(\epsilon)$ at larger $\epsilon$, and represents a successful extension of the Rosenbluth--Putvinski theoretical framework. Compared with Chiu \textit{et al.}\cite{Chiu1998}, who included $1/b(\theta)$ only in the pitch-angle scattering term, our factor treats the influence of $b(\theta)$ more consistently at large $\epsilon$. As shown in Fig.~\ref{fig:Gamma-comparison}, the new neoclassical factor is strongly affected by trapping at high $\epsilon$, yet the corrected $\gamma_{new}$ is still consistent with the original values in the small-$\epsilon$ limit up to order $\sqrt{\epsilon}$. This indicates that our theory can encompass the original theory in large-aspect-ratio cases and successfully extend the applicability range of the original factor.

Then we can obtain the growth rate of REs produced by the under the assumption $E/E_c \gg 1$
\begin{equation}
    \frac{1}{\tau} \frac{\partial n_{\text{r}}}{\partial t} = \frac{1}{\tau \ln \Lambda} \left( \frac{\pi \beta}{2} \right)^{1/2} \left( 1 + \frac{8\pi}{9\beta} \right)^{1/2}.
\label{normal}
\end{equation}
\begin{equation}
    \beta = \frac{2\gamma_{n}}{3(Z+1)} \left( \frac{E}{E_c} \right)^2
\end{equation}
Considering the remaining two limiting cases in Ref.~\cite{Rosenbluth1997}, one is to neglect pitch-angle scattering ($Z=-1$), which gives a simple avalanche rate:
\begin{equation}
    \frac{\partial n_{\text{r}}}{\partial t} \approx \frac{n_{\text{r}}}{2\tau \ln \Lambda} \left( \frac{E}{E_{\text{c}}} - 1 \right).
\label{minus}
\end{equation}
The other corresponds to the limit of very small $E/E_c-1$, in which the critical momentum satisfies $p_{\mathrm{crit}} \gg 1$ and the electrons exhibit a strongly anisotropic distribution:
\begin{equation}
    \frac{1}{n_{\text{r}}} \frac{\partial n_{\text{r}}}{\partial t} = \frac{1}{\tau (Z+1) \ln \Lambda} \frac{E}{E_{\text{c}}} \left( \frac{E}{E_{\text{c}}} - 1 \right).
\label{small}
\end{equation}
By combining Eqs.~(\ref{normal}), (\ref{minus}), and (\ref{small}), the modified avalanche equation is obtained:
\begin{align}
    &\Gamma_\mathrm{ava} = \frac{1}{\tau \ln \Lambda} \sqrt{\frac{\pi \gamma_{n}}{3(Z+5)}} \left( \frac{E}{E_{\text{c}}} - 1 \right) \quad \times \nonumber \\
    &\left( 1 - \frac{E_{\text{c}}}{E} + \frac{4\pi (Z+1)^2}{3\gamma_{n}(Z+5)(E^2/E_{\text{c}}^2 + 4/\gamma_{n}^2 - 1)} \right)^{-1/2}.
\label{eq:final}
\end{align}
Note that the new result reduces to Eq.~(11) in \cite{Rosenbluth1997} in the large aspect ratio limit ($\epsilon \ll 1$).

\section{Numerical Simulation}
\subsection{Bounce-averaged simulation}
In this section, we utilize the kinetic module in the RE simulation code DREAM to model avalanche growth while retaining neoclassical corrections. As a hybrid dynamic program, DREAM can flexibly process different types of electrons while retaining complete physical information. It uses a bounce-averaged drift-kinetic equation \cite{Hoppe2021}:

{
\begin{equation}
\frac{\partial f}{\partial t} = \sum_{m,n} \frac{1}{\mathcal{V}'} \frac{\partial}{\partial z^m} \left[ \mathcal{V}' \left( - \{A^m\} f + \{D^{mn}\} \frac{\partial f}{\partial z^n} \right) \right] + \{S\},
\end{equation}

The distribution function $f=f(t,r,p,\xi_0)$ is expressed in the reduced coordinates $\mathbf z=(r,p,\xi_0)$. Here, $r$ labels the magnetic flux surface, $p$ is the momentum magnitude, and $\xi_0$ is the pitch-angle cosine at the minimum magnetic-field strength $B_{\min}$. In the zero-orbit-width approximation, finite Larmor-radius effects and cross-field orbit drifts are neglected. The coefficients $A^m$ and $D^{mn}$ are the contravariant components of the phase-space advection vector and diffusion tensor. The terms $-{A^m}f$ and ${D^{mn}}\partial f/\partial z^n$ describe systematic advection and diffusion, respectively, in conservative form. Curly brackets denote the bounce average,
\begin{equation}
\begin{aligned}
{X}
&=
\frac{1}{\mathcal V'}
\int_0^{2\pi}\mathrm d\zeta
\int_0^{2\pi}\mathrm d\phi
\oint \mathrm d\theta,\sqrt{g},X,\
\mathcal V'
&=
\int_0^{2\pi}\mathrm d\zeta
\int_0^{2\pi}\mathrm d\phi
\oint \mathrm d\theta,\sqrt{g},
\end{aligned}
\end{equation}
where $\zeta$, $\phi$, and $\theta$ are the gyrophase, toroidal angle, and poloidal angle. The orbit integral covers a complete poloidal transit for passing electrons and both legs of the bounce motion for trapped electrons. The factor $\mathcal V'$ provides the volume measure in the reduced phase space. The associated phase-space Jacobian and spatial Jacobian are
\begin{equation}
\sqrt{g}
=p^2\frac{B}{B_{\min}}\frac{\xi_0}{\xi},\mathcal J,
\qquad
\mathcal J
=\frac{1}{|\nabla\phi\cdot(\nabla\theta\times\nabla r)|},
\end{equation}
where $\xi$ is the local pitch-angle cosine, satisfying
$\xi^2=1-(1-\xi_0^2)B/B_{\min}$, with its sign determined by the direction of motion. These geometric factors account for the variation of the magnetic field and the orbit-dependent phase-space measure. }

The avalanche effect of runaway electrons is included in the source term $S$.The complete M{\o}ller source is included in the subsequent PTC simulations. DREAM uses an avalanche source equivalent to that in Eq.~(3):
\begin{equation}
\begin{aligned}
\{C_{\text{ava}}\} &= \langle n_{\text{re}} \rangle n_{\text{tot}} c r_0^2 \frac{\{B \delta(\xi - \xi^*)\}}{\langle B \rangle} \frac{1}{p^2} \frac{\partial}{\partial p} \frac{1}{1 - \gamma}, \\
\xi^* &= \sqrt{\frac{\gamma - 1}{\gamma + 1}},
\end{aligned}
\end{equation}
$r_0=e^2/(4\pi\epsilon_0 m_e c^2)$ is the classical electron radius. $\xi^*=\sqrt{1-\lambda_2 b}$ in Eq.~(3), which represents the pitch angle of REs generated by the avalanche source.

In fully kinetic mode, electrons are divided into cold electrons, hot electrons, and runaway electrons, which represented on different kinetic grids. This ensures that REs are simulated without any fluid assumptions, though it consumes a significant amount of computational time. The $\xi$ grid of runaway electrons should be denser to ensure that it can accurately reflect the trapped-passing boundary and its anisotropy, while hot electrons need to be modeled on denser $p$ grids to ensure the accuracy of the runaway-loss boundary. Such heterogeneous grid settings can effectively improve computing efficiency.

The RE avalanche is initialized simultaneously on multiple magnetic flux surfaces in a tokamak with a circular cross-section. For simplicity, we consider a steady-state configuration with spatially uniform and time-independent electric fields and plasma temperatures. In particular, the electric field is assigned the same value at every spatial position, and the $1/R$ variation of the inductive toroidal electric field is not included. This controlled configuration keeps the electric field and other plasma parameters identical across the flux surfaces, ensuring that the differences between them arise solely from variations in the inverse aspect ratio $\epsilon$.

\begin{figure}[h]
    \centering
    \begin{minipage}{0.49\textwidth}
        \centering
        \includegraphics[width=1.1\linewidth]{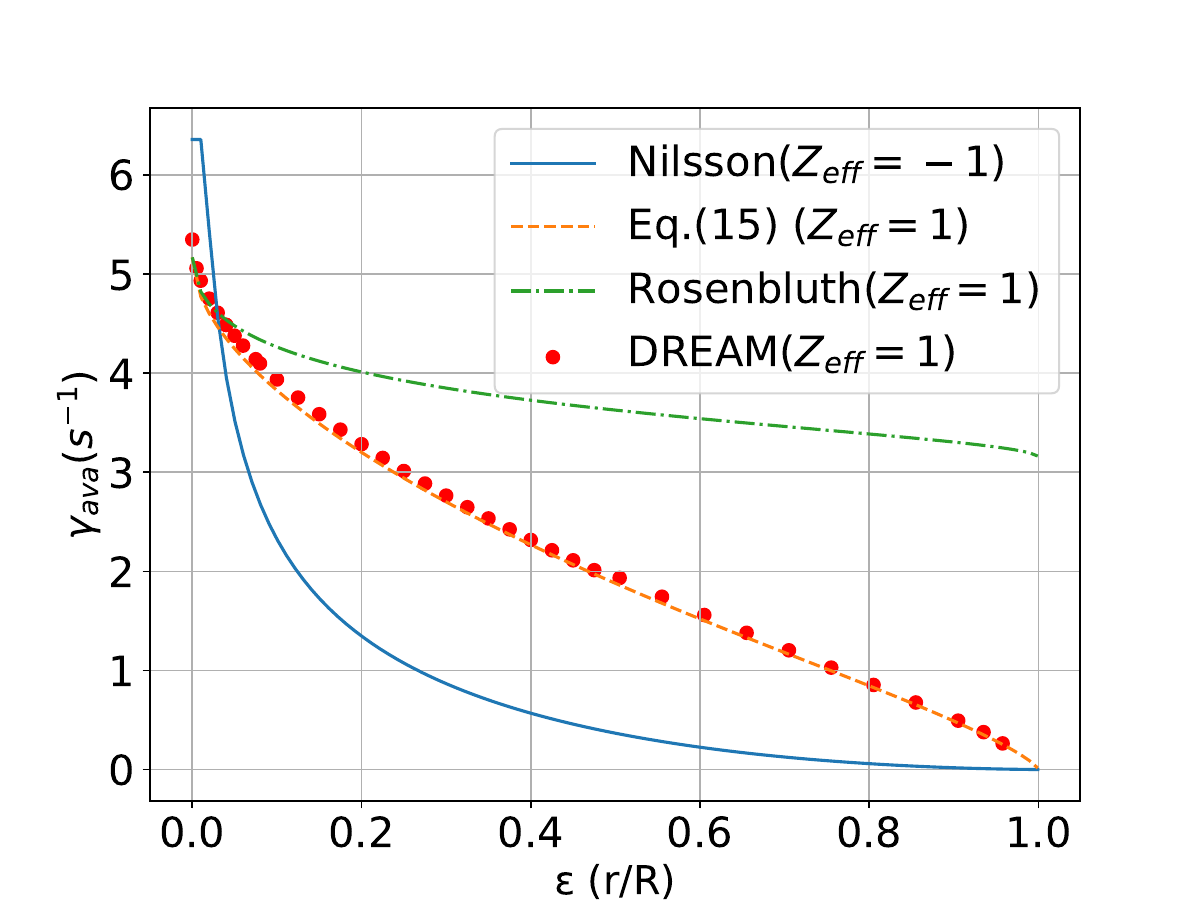}
    \end{minipage}
    \hfill
    \begin{minipage}{0.49\textwidth}
        \centering
        \includegraphics[width=1.1\linewidth]{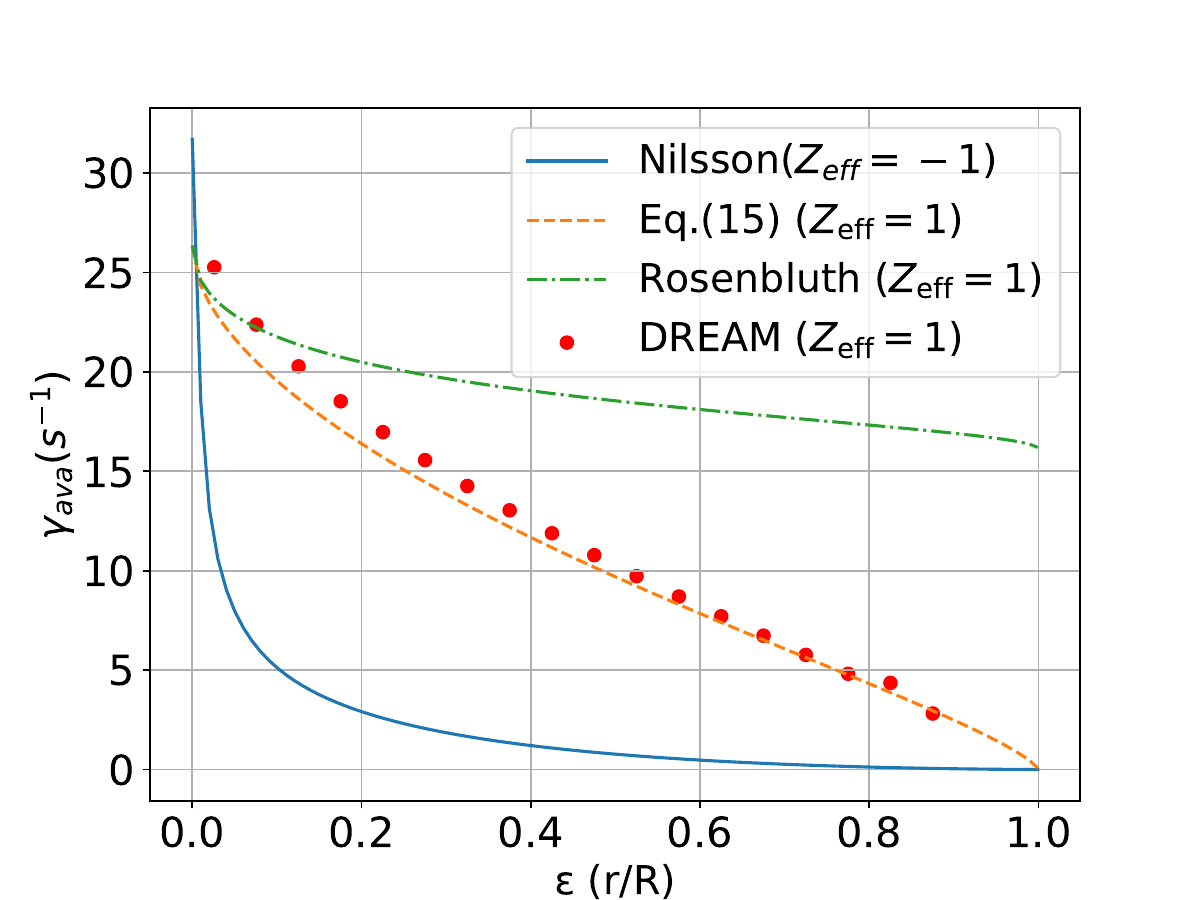}
    \end{minipage}
    \caption{Avalanche growth rate $\gamma_{\mathrm{ava}}$ as a function of $\epsilon$ for low $Z_{\mathrm{eff}}=1$, with $T_e=0.5$ keV and $n_i=2\times10^{19}\,\mathrm{m}^{-3}$. The left and right panels show the low- and high-electric-field cases, $E/E_c=20$ and $105$, respectively.The orange dashed line and the green dashed line differ in the calculation of $\gamma$.}
    \label{fig:gamma-low}
\end{figure}

The avalanche growth rates on different flux surfaces obtained from DREAM simulations are shown as red dots in Fig.~\ref{fig:gamma-low}. These rates are extracted from long-time simulations after the exponential growth phase has saturated to a constant value. The theoretical prediction from Eq.~(\ref{eq:final}) is plotted as an orange dashed line and shows excellent agreement with the DREAM results across the entire range of $\epsilon$. For comparison, the Rosenbluth result (Eq.~(18) in \cite{Rosenbluth1997}, evaluated in its integral form without series expansion) and the result of Eq.~(A.14) in \cite{Nilsson2015} are also plotted. In the small-$\epsilon$ regime ($\epsilon < 0.05$), the Rosenbluth result agrees well with both Eq.~(\ref{eq:final}) and the DREAM simulations. However, at larger $\epsilon$, significant discrepancies emerge. It is worth noting that the fluid model in DREAM can also reproduce a similar avalanche growth rate curve by employing the modified trapped-particle fraction (Eq.~B.16 in \cite{Hoppe2021}). However, the accuracy of this adjustment is restricted to the small-$\epsilon$ regime ($\epsilon \lesssim 0.4$).
\begin{figure}[h]
    \centering
    \begin{minipage}{0.49\textwidth}
        \centering
        \includegraphics[width=1.05\linewidth]{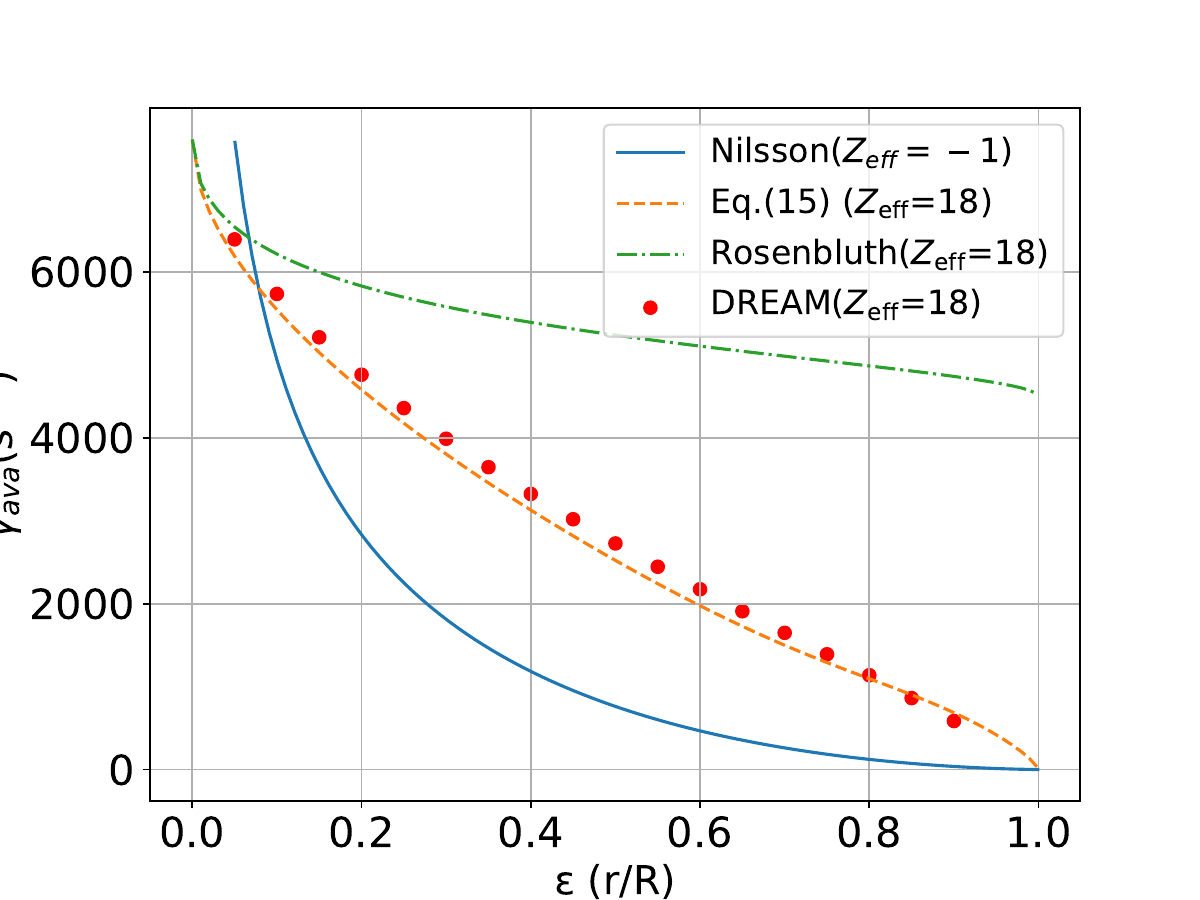}
    \end{minipage}
    \hfill
    \begin{minipage}{0.49\textwidth}
        \centering
        \includegraphics[width=1.05\linewidth]{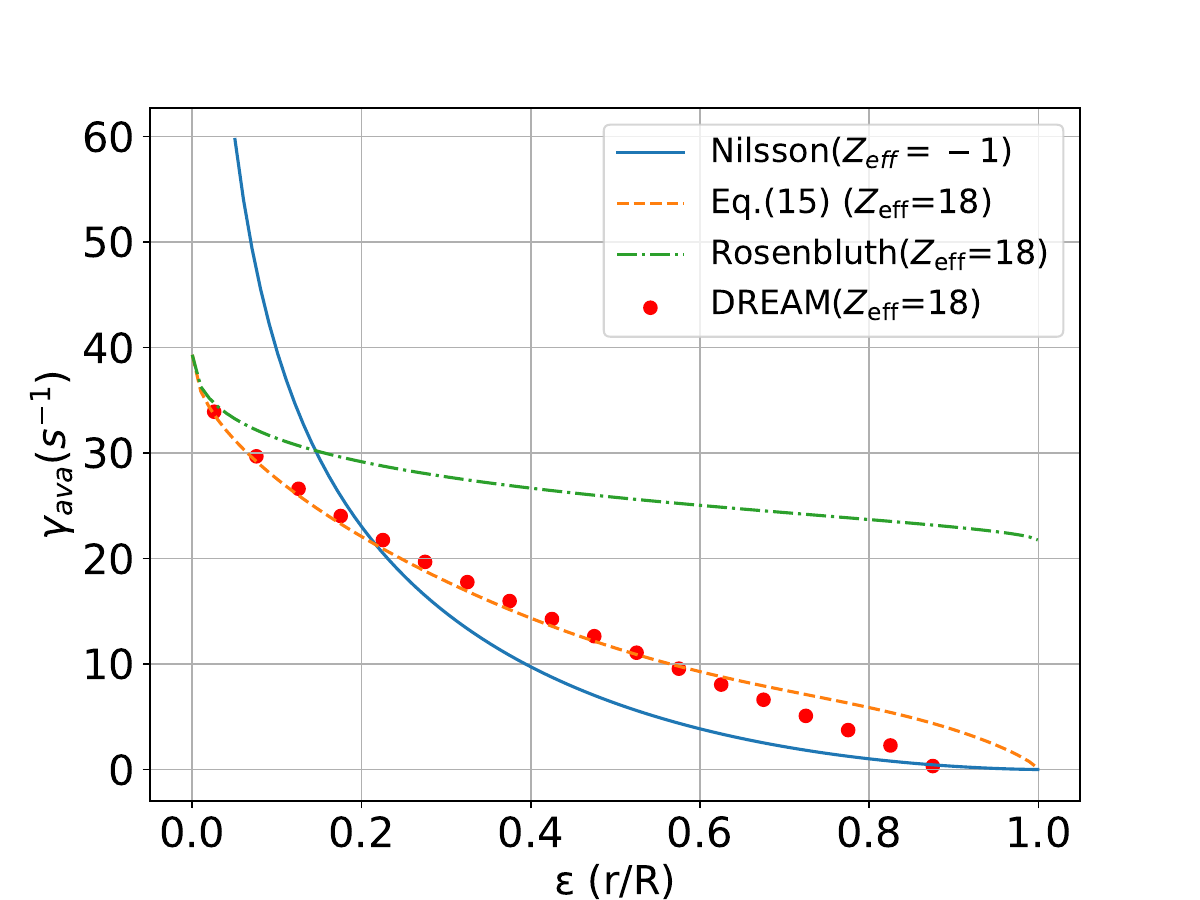}
    \end{minipage}
    \caption{Avalanche growth rate $\gamma_{\mathrm{ava}}$ as a function of $\epsilon$ for high $Z_{\mathrm{eff}}=18$ (Ar), with $T_e=0.5$ keV. The left panel shows the high-density case, $n_i=2\times10^{21}\,\mathrm{m}^{-3}$ and $E/E_c=20$; the right panel shows the high-electric-field case, $n_i=2\times10^{19}\,\mathrm{m}^{-3}$ and $E/E_c=50$.The orange dashed line and the green dashed line differ in the calculation of $\gamma$.}
    \label{fig:gamma-high}
\end{figure}

Under high-density and high-$Z_{\text{eff}}$ conditions (Fig.~\ref{fig:gamma-high}), the parameter space more closely satisfies the validity regime of our theoretical correction, in which pitch-angle scattering dominates the kinetic equation. Consequently, the agreement is even better than in Fig.~\ref{fig:gamma-low}, aligning almost perfectly with the kinetic results. On the other hand, the results of \cite{Nilsson2015} deviate substantially from the other two models in both the small and large $\epsilon$ regimes. This discrepancy arises because the model neglects collisional pitch-angle scattering, which governs the dynamic conversion between trapped and passing secondary REs. As a result, the avalanche growth rate is systematically underestimated at large $\epsilon$, since many secondary electrons born in the trapped region can be scattered into passing orbits and subsequently run away.
In the small-$\epsilon$ regime, collisional effects can also suppress avalanche growth by scattering secondary REs into the opposite moving direction ($\sigma = -1$). This mechanism helps explain the difference in avalanche rates between \cite{Nilsson2015} and the Rosenbluth model at $\epsilon = 0$, which becomes more pronounced in scenarios with large $Z_\mathrm{eff}$.

\begin{figure}[h]
    \centering
    \begin{minipage}{0.49\textwidth}
        \centering
        \includegraphics[width=1.05\linewidth]{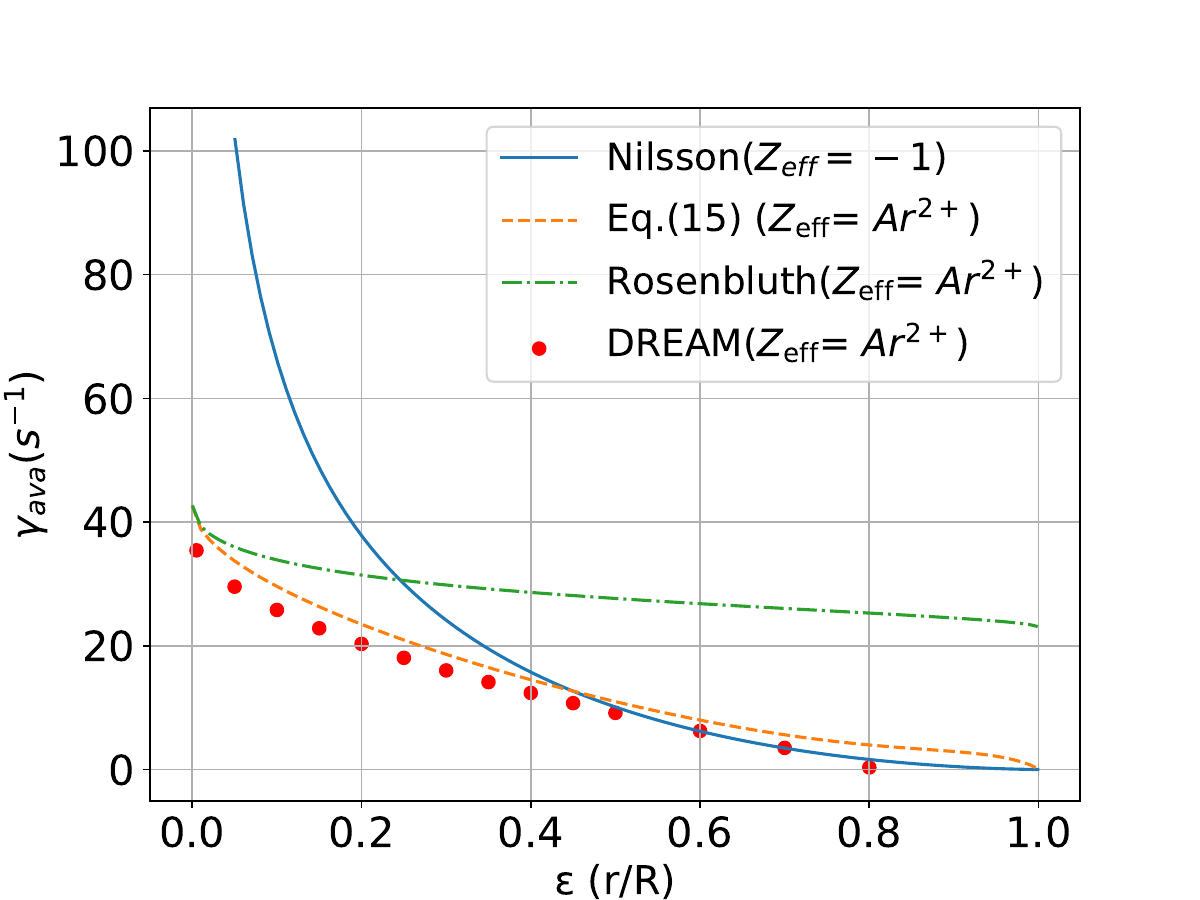}
    \end{minipage}
    \hfill
    \begin{minipage}{0.49\textwidth}
        \centering
        \includegraphics[width=1.05\linewidth]{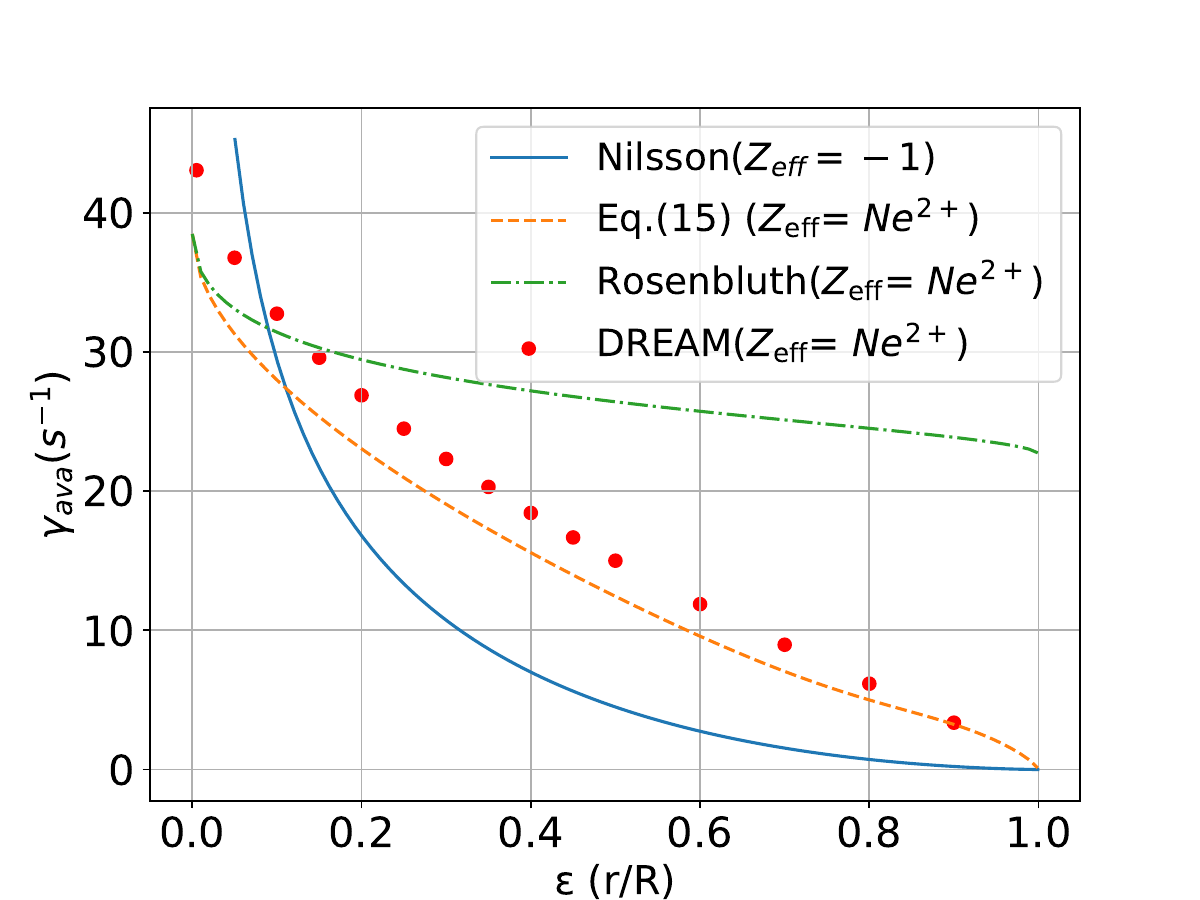}
    \end{minipage}
    \caption{Avalanche growth rate $\gamma_{ava}$ in the presence of partially ionized impurities: (a) partially ionized argon ($\text{Ar}^{2+}$) and (b) partially ionized neon ($\text{Ne}^{2+}$). $T_e=0.5$ keV, $n_i=2\times10^{19}\,\text{m}^{-3}$, and $E/E_c=50$.The orange dashed line and the green dashed line differ in the calculation of $\gamma$.}
    \label{fig:gamma-patial}
\end{figure}

We can further extend our model to incorporate partially ionized impurities. In the presence of a substantial population of high-$Z$ ions, their bound electrons provide an additional source for avalanche multiplication, thereby enhancing RE growth \cite{Vallhagen2020,Hesslow2018}. To account for this effect, we modify the avalanche growth rate by introducing a factor of $n_e^{\mathrm{tot}}/n_e$, and by replacing the denominator $\sqrt{Z+5}$ with $\sqrt{4+\bar{\nu}_S \bar{\nu}_D}$ ($\bar{\nu}_S$ and $\bar{\nu}_D$ are enhancement factors of the slowing-down and pitch-angle scattering frequencies due to partially screened nuclei) to capture the partial screening of high-$Z$ nuclei \cite{Hesslow2019}.

Here, $\bar{\nu}_S$ and $\bar{\nu}_D$ are evaluated at the critical momentum determined by $E/E_c$. Under the presence of argon ions($\text{Ar}^{2+}$) and $E/E_c=50$ condition, $\bar\nu_D \bar\nu_s=151$. As shown in Fig.~\ref{fig:gamma-patial}, the corrected expression yields growth rates in good agreement with DREAM simulation results, with only minor discrepancies at small $\epsilon$. These differences may stem from corrections to the critical electric field $E_c$ introduced in \cite{Hesslow2018}, which are not yet fully incorporated into our model. By contrast, the formulation in \cite{Nilsson2015} accounts only for the $n_e^{\mathrm{tot}}/n_e$ factor without including partial screening effects, leading to a significant overestimation of avalanche growth rates in the small-$\epsilon$ regime.

\subsection{Monte Carlo simulation}
 Next, we validate the new theoretical results against the Monte Carlo code PTC \cite{Wang2021}, in order to assess the roles of finite-orbit-width (FOW) effects and collisional detrapping, both of which are neglected in the bounce-averaged formulation. As a full-orbit test-particle code, PTC follows charged-particle trajectories in tokamaks with fully three-dimensional magnetic fields. By incorporating a complete collision operator, including both the Landau operator and knock-on collisions modeled with the M{\o}ller cross section, PTC can resolve the RE avalanche process from first principles.

{
In the large-angle collision model, the background thermal electrons are assumed to be stationary relative to the primary REs, i.e., $p\gg m_0v_{\mathrm{th}}$. For a primary RE with Lorentz factor $\gamma_0$, the probability of generating a secondary electron during one time step $\mathrm{d}t$ is given by \cite{Celestin2010,Lehtinen1999}
\begin{equation}
P=n_{\mathrm e}v_0,\mathrm{d}t
\int_{\gamma_{\mathrm c}}^{(\gamma_0+1)/2}
\frac{\mathrm{d}\sigma}{\mathrm{d}\gamma_{\mathrm s}}
(\gamma_0,\gamma_{\mathrm s}),\mathrm{d}\gamma_{\mathrm s},
\label{eq:PTC_probability}
\end{equation}
where $n_{\mathrm e}$ is the thermal-electron density, $v_0$ is the velocity of the primary RE, and $\gamma_{\mathrm s}$ is the Lorentz factor of the secondary electron. The integral represents the total cross section for producing a secondary electron within the allowed energy range, so that $P$ determines whether a knock-on collision occurs during the time step.

The energy distribution of the generated secondary electron is determined by the M{\o}ller differential cross section \cite{Moller1932,Embreus2018,PhysRevLett.114.155001},
\begin{equation}
{
\begin{aligned}
\frac{\mathrm{d}\sigma}{\mathrm{d}\gamma_{\mathrm{s}}}
={}&
\frac{2\pi r_0^2\gamma_0^2}
{(\gamma_{\mathrm{s}}-1)^2(\gamma_0-\gamma_{\mathrm{s}})^2}
\Bigg\{
\frac{(\gamma_0-1)^2}{\gamma_0^2-1}
\\
&-
\frac{(\gamma_{\mathrm{s}}-1)(\gamma_0-\gamma_{\mathrm{s}})}
{\gamma_0^2(\gamma_0^2-1)}
\Bigl[
2\gamma_0^2+2\gamma_0-1
-(\gamma_{\mathrm{s}}-1)(\gamma_0-\gamma_{\mathrm{s}})
\Bigr]
\Bigg\}.
\end{aligned}
}
\label{eq:Moller_cross_section}
\end{equation}
where $r_0=q^2/(4\pi\epsilon_0m_0c^2)$ is the classical electron radius. The lower limit $\gamma_{\mathrm c}$ regularizes the low-energy divergence and avoids double counting the small-angle collisions described by the Landau operator, while $(\gamma_0+1)/2$ is the maximum energy assigned to the secondary electron. In the Monte Carlo simulation, Eq.~(\ref{eq:PTC_probability}) determines whether a secondary electron is generated, and its energy is then sampled according to Eq.~(\ref{eq:Moller_cross_section}).
}

\begin{figure}[h]
     \centering
      \includegraphics[width=0.65\linewidth]{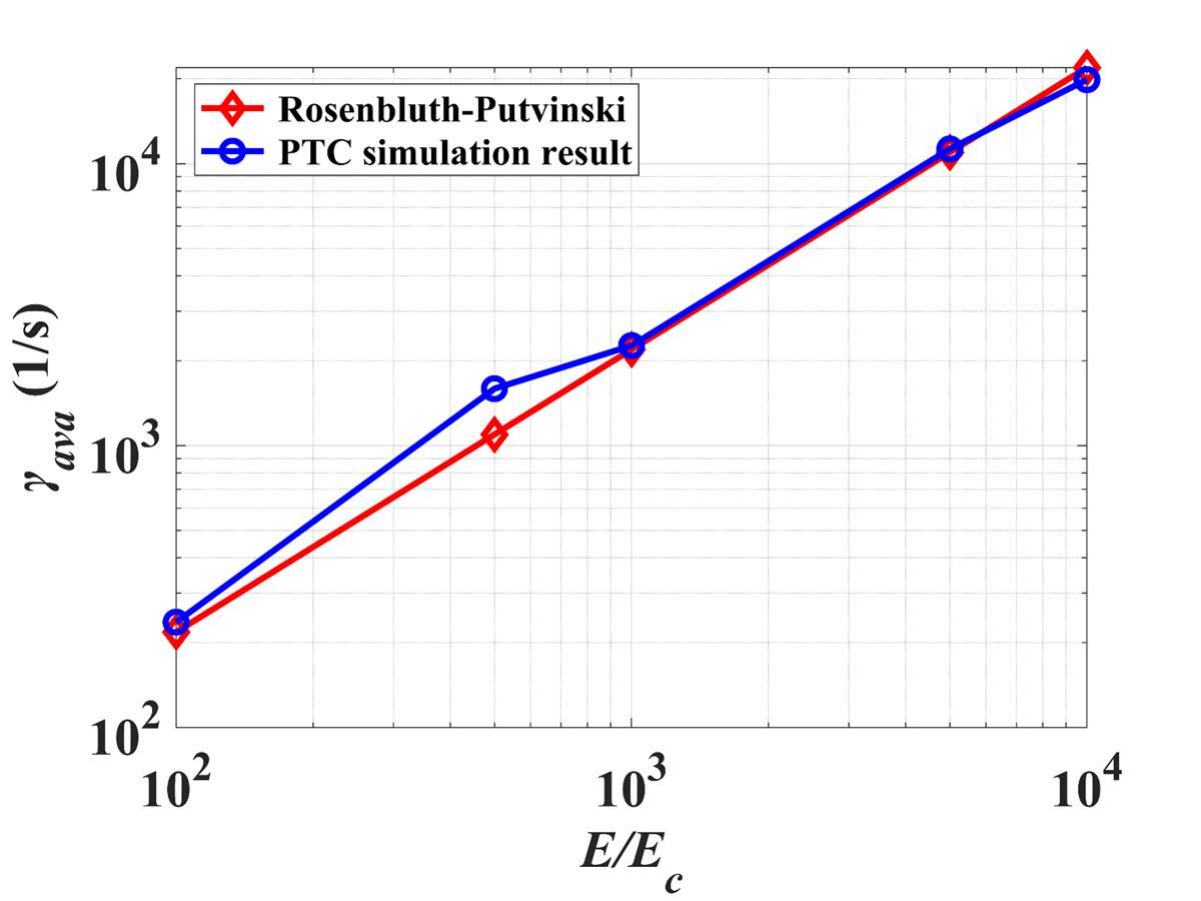}
  \caption{PTC simulation results for the RE avalanche growth rate on the magnetic axis. The original theory of Ref.~\cite{Rosenbluth1997} is shown by the red line with diamonds, while the PTC results are shown by the blue line with circles.}
    \label{fig:gamma-ptc}
\end{figure}

\begin{figure}[h]
    \centering
    \includegraphics[width=0.65\linewidth]{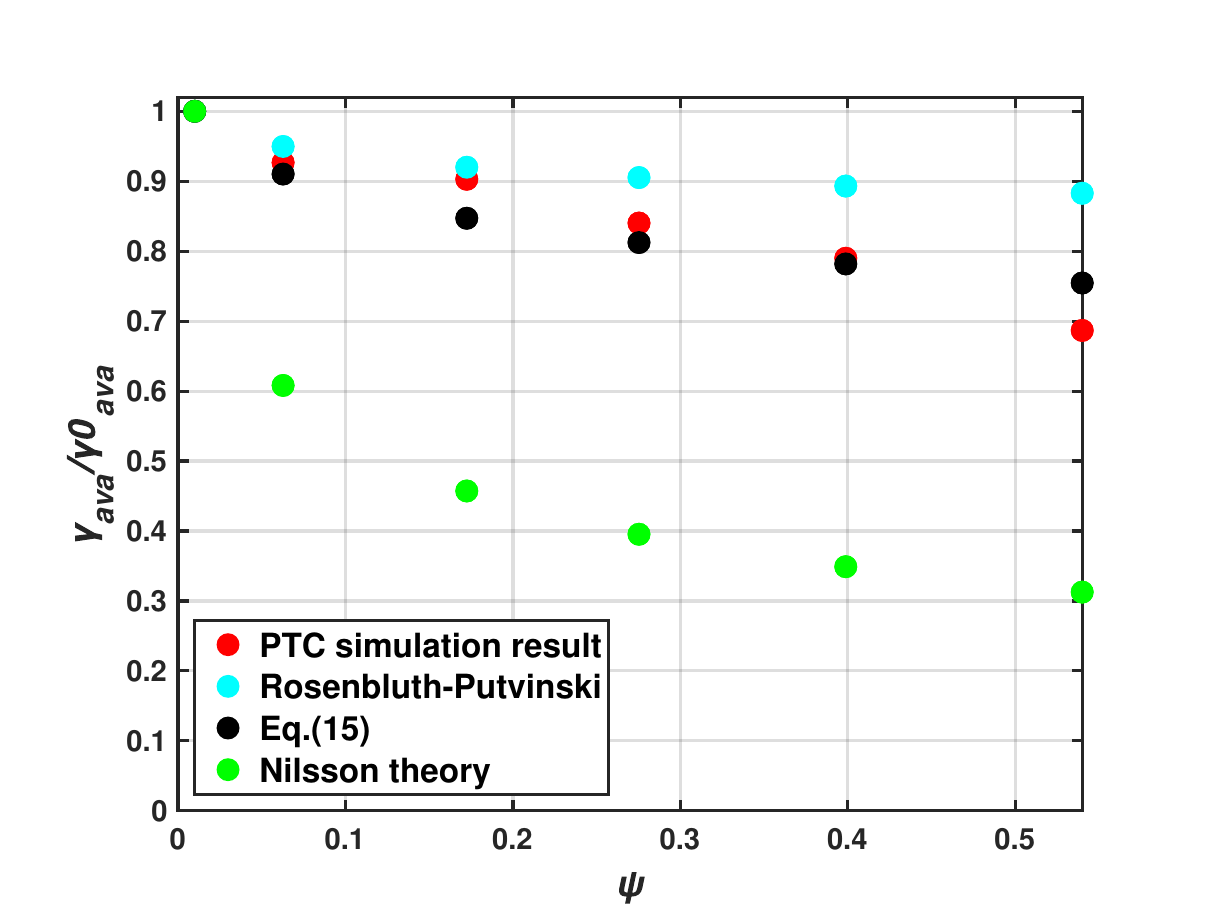}
    \caption{Variation of the avalanche growth rate across flux surfaces for $E=100E_c$ from PTC simulations, normalized by the on-axis value $\gamma_{\mathrm{ava}}(\psi=0)$. Here, $\psi$ denotes the normalized poloidal magnetic flux, with an aspect ratio of 3 at $\psi=1$. Predictions from the Rosenbluth~\cite{Rosenbluth1997}, Nilsson~\cite{Nilsson2015}, and Eq.~\eqref{eq:final} models are shown in blue, green, and black, respectively, together with the PTC simulation results in red.}
    \label{fig:ptc100}
\end{figure}

Our particle simulations employ the magnetic geometry of the EAST tokamak (machine aspect ratio $R/a\sim 3$) with a uniform electric field profile. RE seeds are initialized uniformly across magnetic surfaces.All other simulation parameters are kept identical to those of the high-$Z_{\mathrm{eff}}$ DREAM case ($Z_{\mathrm{eff}}=18$) to ensure a consistent comparison and validate our calculations. The avalanche growth rate on the magnetic axis from the PTC simulation is shown in Fig.~\ref{fig:gamma-ptc}, which demonstrates good agreement with the Rosenbluth model. This proves that the code can accurately capture the avalanche process. Fig.~\ref{fig:ptc100} illustrates the avalanche growth rate at different flux surfaces. The behavior of the PTC results is similar to that of the DREAM results, remaining consistent with the Rosenbluth model in the low-$\epsilon$ regime ($\epsilon < 0.05$), whereas in the high-$\epsilon$ regime, The PTC growth rate converges more closely to the prediction of our model than to those of the Rosenbluth or Nilsson models. This declining trend with $\epsilon$ is consistent with that observed in the RAMc simulation results (Fig.~6 of \cite{McDevitt2019}). Overall, the PTC results agree well with our theoretical prediction. The remaining small discrepancy may arise from both the finite width of the RE drift orbits, which becomes increasingly important at large $\epsilon$, and the complete retention of the M{\o}ller source in PTC.Within the parameter range considered here, however, these deviations remain small relative to the differences among the theoretical models.

At extremely high electric fields ($E \gtrsim 10^{3} E_c$), $p_\mathrm{crit}$ becomes sufficiently small that collisional detrapping caused by pitch-angle scattering becomes important, indicating a breakdown of the bounce-averaged approximation \cite{McDevitt2019}. This behavior is also observed in the PTC simulations. The result is consistent with Fig.~6 of Ref.~\cite{McDevitt2019}, which identifies the boundary of applicability for our theoretical revisions.

For a representative ITER disruption scenario with impurity injection ($T_e = 20$ eV, $n_e = 10^{21}\,\mathrm{m}^{-3}$, $I_p = 15$ MA), the inductive electric field is approximately $E \sim 53 E_c$. At a critical momentum of $p_c \approx 0.138 m_0 c$, the pitch-angle scattering rate $\nu_D$ is about $1.11 \times 10^{5}\,\mathrm{s}^{-1}$, yielding a collisional detrapping time $\tau_{\mathrm{dt}} \equiv \epsilon / \nu_D$ \cite{helander2005collisional}. The corresponding effective collisionality, defined as $\nu_* \equiv \tau_{\mathrm{bounce}} / \tau_{\mathrm{dt}}$, is approximately $0.19$ at $\epsilon=0.2$, where the bounce time is $\tau_{\mathrm{bounce}} = q R_0 / (\epsilon^{1/2} v_{\mathrm{crit}})$.See Appendix~\ref{sec:pure} for the detailed calculation. When the effects of partially ionized impurities are included, partial screening leads to an amplification of both the scattering frequency $\nu_D$ and the critical momentum $p_{\mathrm{crit}}$ \cite{Hesslow2019}. The combined effect is a reduction of $\nu_*$ by $\bar{\nu}_s > 1$ according to Appendix~\ref{app:High-Z}.

These estimates indicate that the bounce-averaged approximation remains valid for typical disruption conditions. A more comprehensive assessment of collisional detrapping effects on avalanche growth will require extending the theoretical framework beyond the banana regime, which is left for future work.

\subsection{Trapped runaways}

\begin{figure}[h]
    \centering
    \includegraphics[width=0.6\linewidth]{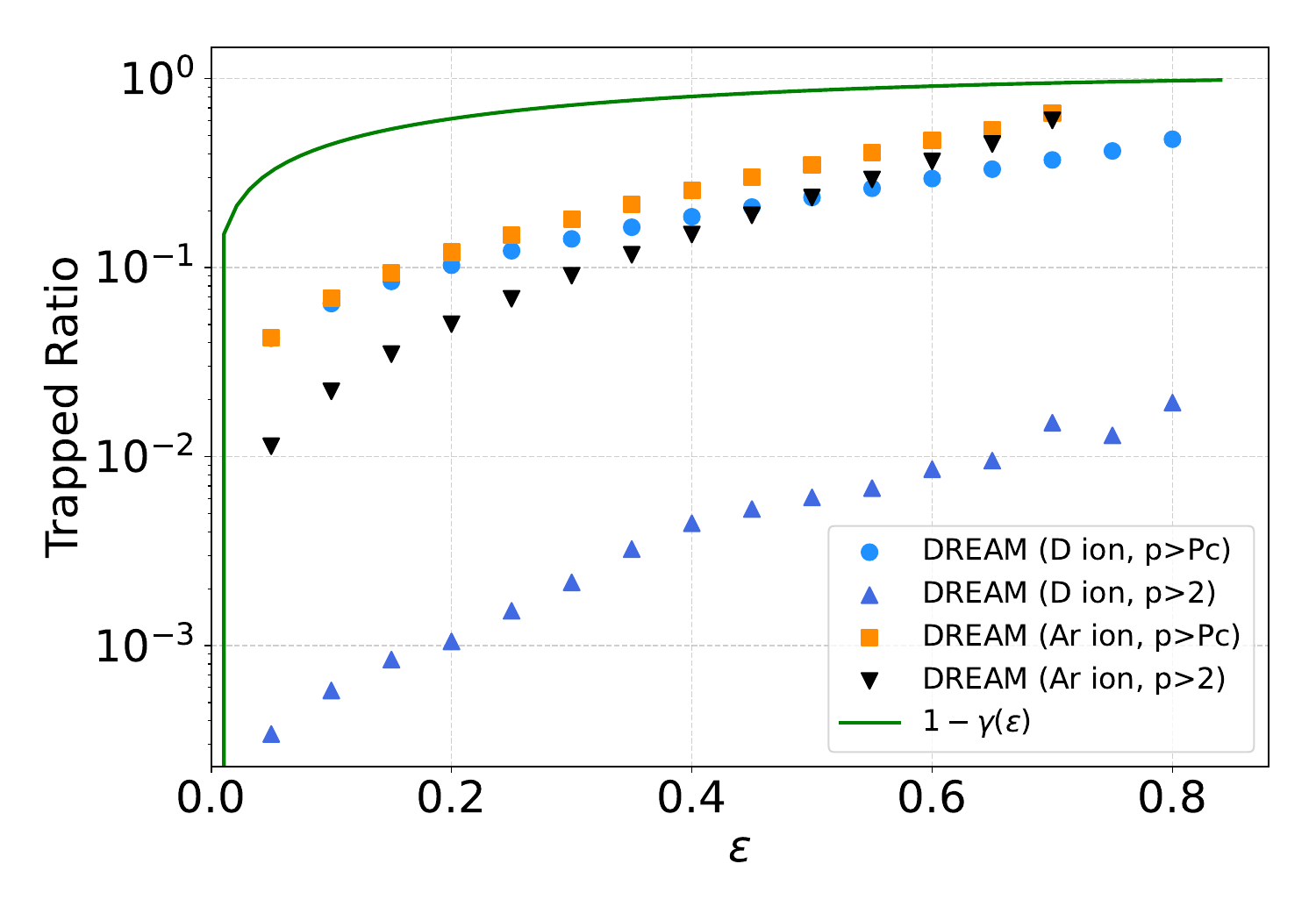}
    \caption{Trapped fraction of REs as a function of $\epsilon$ at $E=20E_c$, obtained from DREAM simulations of avalanching RE distributions. Two measures of the trapped fraction are shown: the blue circles (deuterium) and orange squares (argon, $Z_\mathrm{eff}=18$) denote the fraction of trapped REs in the total RE population, while the triangles denote the trapped fraction in the high-energy regime ($p>2$). The green line represents the effective trapped fraction, $1-\gamma(\epsilon)$.}
    \label{fig:gamma-trapped}
\end{figure}

The population of trapped REs arising from neoclassical effects can be substantial, leading to significant corrections to the avalanche growth rate derived above. Here, the neoclassical effect refers specifically to our calculation of the trapped-particle contribution. By extending the large-aspect-ratio approximation, we introduce revised integration limits to account for the trapped-particle fraction in the spatially varying magnetic field. More accurately including these additional trapped electrons leads to a reduction in the avalanche growth rate. The difference between our revised theoretical results and the original Rosenbluth prediction in Sections 3.1 and 3.2 can thus be interpreted as the contribution associated with this additional trapped population. These electrons maintain approximately constant energy while trapped and do not contribute to the subsequent exponential avalanche growth. In applying neoclassical effects to RE avalanches, our treatment accounts for the exclusion of trapped knock-on secondary electrons in the $Z_{\mathrm{eff}}=-1$ limit and incorporates the enhanced trapping associated with pitch-angle scattering in the $Z_{\mathrm{eff}}\gg1$ regime. However, the present work does not separately quantify these two effects in detail. In our next work, Further experimental and numerical investigations in more realistic tokamak configurations will be undertaken to distinguish their contributions and develop a more comprehensive understanding of neoclassical effects.

Fig.~\ref{fig:gamma-trapped} shows the trapped fraction of the total RE population (with momentum exceeding the critical value) obtained from DREAM simulations of avalanching RE distributions at $E/E_c = 20$, together with the corresponding effective trapped fraction $1-\gamma(\epsilon)$. Owing to the electric-field-induced peaking of the pitch-angle distribution\cite{PhysRevLett.114.155001}, the trapped RE fraction is lower than that expected for an isotropic distribution; nevertheless, it still scales as $\epsilon$. For $\epsilon \gtrsim 0.2$, the trapped fraction increases in the presence of high-$Z$ impurities and approaches the upper limit given by $1-\gamma(\epsilon)$. Furthermore, we note that in the case of deuterium ions, the trapped REs are more concentrated in the low-energy region, and their trapped fraction drops by two orders of magnitude at higher energies, as shown in Fig.~\ref{fig:gamma-trapped}. This is consistent with our experimental observation that high-energy REs are predominantly in the passing state \cite{hoppe2021spatiotemporal}. In contrast, the situation differs for high-$Z$ ions, where the trapped REs tend to populate the higher-energy region, although the total RE population decreases. This behavior may be related to the scattering of high-energy REs by high-$Z$ impurities.

\begin{figure}[h]
    \centering
    \includegraphics[width=0.6\linewidth]{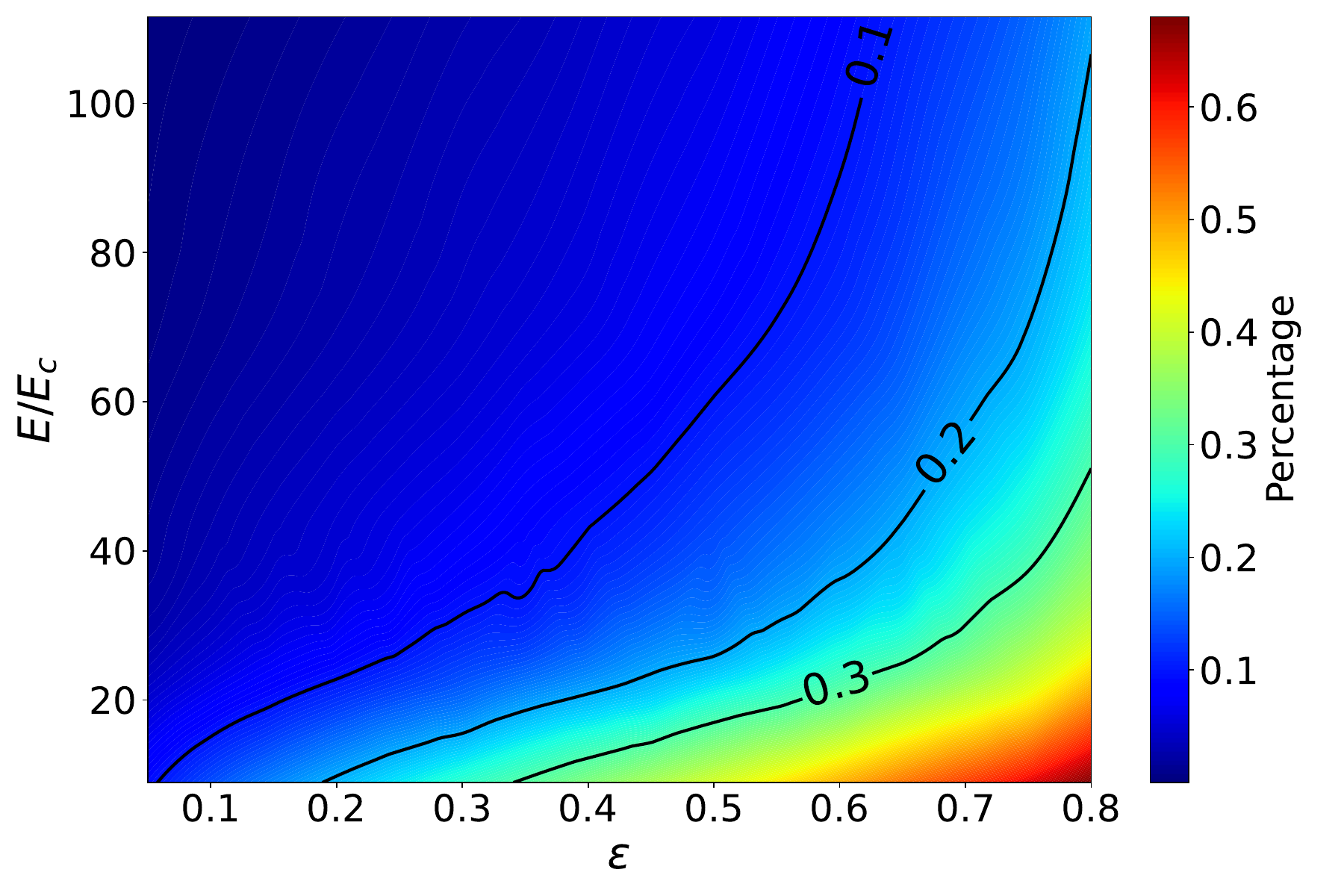}
    \caption{The proportion of trapped REs in the total RE population for different $\epsilon$ and electric fields, with $Z_{\mathrm{eff}}=1$, $T_e=0.5$ keV, and $n_i=2\times10^{19}\,\mathrm{m}^{-3}$. The solid black lines indicate contours of trapped-RE proportion.}
    \label{fig:trapped percentage cave}
\end{figure}

The trapped fraction for $E/E_c > 10$ for various values of $\epsilon$ is also shown in Fig.~\ref{fig:trapped percentage cave}, revealing a systematic decrease at higher electric fields. To obtain a significant trapped-RE population at $\epsilon \sim 0.2$, a moderate electric field $E \lesssim 20 E_c$ is required, a condition that can arise during the later phase of the current quench in a disruption or during current ramp-up in start-up. This finding provides a large number of low-energy REs by compensating for the trapping effect that was missing in the original avalanche calculation. The results indicate that small-aspect-ratio devices, such as spherical tokamaks, may favor the production of a relatively large trapped-RE population, particularly when impurity injection is present. Such conditions enhance radiative losses and increase the likelihood of exciting kinetic and MHD instabilities through particle-mode resonances\cite{Lvovskiy2018,Lu2024DoubleTearing,Ma2025Sawtooth}.

\section{Conclusions}
In this work, a revised runaway electron avalanche rate expression is derived through an accurate treatment of the relativistic bounce-averaged Fokker-Planck equation, which demonstrates that neoclassical effects reduce the avalanche growth rate.This formulation successfully extends the range of applicability of the original theory by self-consistently including both trapping effects and pitch-angle scattering.The revised avalanche growth rate is consistent with both bounce-averaged and full-orbit kinetic simulation results. Given the high computational cost of fully kinetic RE simulations, this work provides an efficient yet accurate closure that can be coupled to fluid and reduced models of RE avalanche, and is compatible with existing avalanche models that include radiative losses\cite{PhysRevLett.114.155001} and particle-screening effects\cite{Hesslow2019}.

The rapid decrease of the avalanche growth rate with increasing $\epsilon$ highlights the significant role of trapped RE generation in the avalanche process. We present results for the trapped-RE fraction over parameter ranges relevant to tokamak disruption and start-up scenarios, which exceed the estimates of several previous studies \cite{Liu2016,Liu2022}. These findings identify the avalanche mechanism as an important source of trapped REs and provide a plausible explanation for experimentally observed bursts of kinetic instabilities associated with runaway electrons \cite{Liu2021CAE,Lvovskiy2018,Fer2025}.

Beyond disruptions, REs also play a pivotal role during the start-up phase of superconducting tokamaks \cite{Hoppe2022}. Synchrotron radiation measurements in present-day devices suggest the formation of hollow RE density profiles during current ramp-up \cite{Hoppe2021-1,Finken1990,Dong2023}. Such off-axis localization of avalanche generation promotes particle trapping due to neoclassical effects, an effect that is particularly important in spherical tokamaks. Our bounce-averaged calculation remains valid under typical start-up conditions, making it suitable for modeling RE behavior during start-up in ITER and STEP.

In future work, we will extend the calculation of the effective trapping fraction and avalanche growth rate to incorporate additional physical effects and extend the model beyond its current validity regime. Beyond $\epsilon$, the effects of plasma shaping, especially elongation $\kappa$ and triangularity $\delta$, should also be incorporated into the $\gamma$ factor to account for variations in avalanche growth. To address more strongly collisional regimes in which the bounce-averaging approach breaks down \cite{McDevitt2019}, future work will employ fully kinetic formulations to characterize avalanche growth rates at ultra-high electric fields.

\ack{Qihang Li extends his deepest appreciation to M. Hoppe, C.J. McDevitt, P. Aleynikov, Yeongsun Lee and Jian Liu for their insightful academic guidance and support. Special thanks are also due to Meng Chit Ho, Yunfei Zhao, and Jinhang Li for their engaging and enthusiastic discussions throughout this work. We also acknowledge the high-performance computing platform of Peking University for providing the necessary computational resources.}

\funding{This research was supported by the Fundamental Research Funds for the Central Universities through the State Key Laboratory of Nuclear Physics and Technology at Peking University, and the National Natural Science Foundation of China (Grant No. 12575227).}

\section*{Appendix}
\appendix
\section{Analysis of runaway electron collisionality $\nu_*$}
\label{app:collisionality}

This appendix provides an analysis of the electron collisionality $\nu_*$. In the first part we calculate the baseline $\nu_*$ for a pure plasma. The second part takes into account partial screening effects from high-$Z$ impurities. The notation follows standard neoclassical definitions: $\nu_* = \tau_{\text{bounce}}/\tau_{\text{dt}}$, where the bounce time $\tau_{\text{bounce}} = qR_0/(\varepsilon^{1/2}v)$ and the detrapping time $\tau_{\text{dt}} = \varepsilon/\nu_D$, with $\nu_D$ being the pitch-angle scattering rate.

%-----------------------------------------------------------------------
\subsection{Baseline scenario}
\label{sec:pure}

We adopt representative parameters for a disruption scenario:
electron density \(n_e = 10^{21}\,\mathrm{m}^{-3}\), electron temperature
\(T_e = 20\,\mathrm{eV}\), Coulomb logarithm \(\ln\Lambda = 9.43\), plasma
current \(I_p = 15\,\mathrm{MA}\), minor radius \(a = 2\,\mathrm{m}\), major
radius \(R_0 = 6.2\,\mathrm{m}\), inverse aspect ratio
\(\varepsilon = 0.2\), safety factor \(q \approx 1\), and effective charge
\(Z_{\mathrm{eff}} = 2\).

The relativistic critical electric field is
\begin{equation}
  E_c = \frac{n_e e^3 \ln\Lambda}{4\pi\epsilon_0^2 m_e c^2} \approx 0.481\,\mathrm{V\,m^{-1}}.
\end{equation}
The inductive electric field is estimated from Spitzer resistivity. For the given parameters,
\begin{equation}
  \eta_{\text{Sp}} \approx \frac{4\sqrt{2\pi}}{3}\,
  \frac{Z_{\text{eff}} e^2 \sqrt{m_e} \ln\Lambda}{(4\pi\epsilon_0)^2 (k_B T_e)^{3/2}}
  \approx 2.17\times 10^{-5}\,\Omega\,\mathrm{m}.
\end{equation}
With a uniform current density $J = I_p/(\pi a^2) \approx 1.19\times 10^6\,\mathrm{A\,m^{-2}}$, the electric field becomes
\begin{equation}
  E = \eta_{\text{Sp}} J \approx 25.8\,\mathrm{V\,m^{-1}}, \qquad
  \frac{E}{E_c} \approx 53.6.
\end{equation}
The critical runaway momentum is obtained from the force balance $E/E_c = 1 + 1/p_c^2$:
\begin{equation}
  p_c = \frac{1}{\sqrt{E/E_c - 1}} \approx 0.138,
  \label{eq:pc}
\end{equation}
which corresponds to a velocity $v \approx 0.137\,c \approx 4.10\times 10^7\,\mathrm{m\,s^{-1}}$.

The pitch‑angle scattering rate at this velocity is
\begin{equation}
  \nu_D(v) = \frac{n_e e^4 \ln\Lambda}{4\pi m_e^2 \epsilon_0^2 v^3} \approx 1.11\times 10^5\,\mathrm{s^{-1}}.
\end{equation}
The relevant time scales are the detrapping time $\tau_{\text{dt}} = \varepsilon/\nu_D \approx 1.80\times 10^{-6}\,\mathrm{s}$ and the bounce time $\tau_{\text{bounce}} = q R_0/(\varepsilon^{1/2} v) \approx 3.39\times 10^{-7}\,\mathrm{s}$. The baseline effective collisionality is therefore
\begin{equation}
  \nu_*^0 = \frac{\tau_{\text{bounce}}}{\tau_{\text{dt}}} \approx 0.188.
\end{equation}
This value is already well below unity, indicating that the REs near critical momentum are already in
the banana regime even before impurities are introduced. The calculation shows
that \(\nu_*^0<1\) can be satisfied at higher plasma temperatures or lower electric
field. In very
low-temperature cases (\(T_e<5\,\mathrm{eV}\)) with large plasma currents, the plasma parameters give
\(\nu_*>1\). In this regime, significant detrapping of runaway electrons can
restore the avalanche growth rate toward the value obtained without
neoclassical correction, as shown in \cite{McDevitt2019}.

Following the analysis of McDevitt and Tang \cite{McDevitt2019}, these estimates provide an initial assessment of the collisionality conditions required for applying the bounce-averaged approximation. For the parameters considered here, the estimated collisionality reaches $\nu^{}\simeq0.19$ at $T_{\mathrm e}=20,\mathrm{eV}$. Although this value is not deeply within the collisionless banana regime, our PTC simulations indicate that banana-orbit effects persist and that the bounce-averaged treatment remains applicable under the specific current-density, impurity, and electric-field conditions employed in this work. As demonstrated by Arnaud and McDevitt \cite{Arnaud2024}, the boundary of this regime cannot be determined from $\nu^{}$ alone, since it also depends on the current density, impurity species, partial-screening effects, and the temperature obtained from radiative power balance. A more systematic validation will therefore require benchmarking the PTC results against these criteria over a broader parameter range and extending the theoretical treatment into the more collisional regime.
%-----------------------------------------------------------------------
\subsection{High-$Z$ impurity scenario}
\label{app:High-Z}

When high-$Z$ impurities, such as argon, are injected, strong radiative
cooling reduces the plasma temperature and can lead to a stronger inductive
electric field. In addition, the effective scattering frequency
\(\bar{\nu}_s\) can increase because of partial screening effects
. However, the enhanced collisionality can also modify the
critical momentum required for electrons to run away.

It is convenient to introduce the velocity-independent collision coefficients $\bar{\nu}_s$ and $\bar{\nu}_D$, defined by $\bar{\nu}_s=\nu_s p^3/\gamma^2$ and $\bar{\nu}_D=\nu_D p^3/\gamma$.
In the presence of impurity scattering, both $\bar{\nu}_s$ and $\bar{\nu}_D$ can increase due to partial-screening effects \cite{Hesslow2018}. The critical momentum scales according to
\begin{equation}
  p_\star = p_c\;\bigl(\bar\nu_D\,\bar\nu_s\bigr)^{1/4},
  \label{eq:p_new}
\end{equation}
where $p_c$ is the critical momentum of the baseline pure-plasma case (Eq.~\ref{eq:pc}). %Equation~(\ref{eq:p_new}) shows that increasing $\bar\nu_s$ pushes the critical momentum to a higher value.

Assumging $p_\star\ll 1$, the general scaling of the collisionality near $p=p_\star$ follows from the definitions $\tau_{\text{bounce}} \propto p^{-1}$ and $\tau_{\text{dt}} \propto p^3/\bar\nu_D$, giving
\begin{equation}
  \nu_* = \frac{\tau_{\text{bounce}}}{\tau_{\text{dt}}} \propto \frac{\bar\nu_D}{p_\star^4}.
  \label{eq:nustar_general}
\end{equation}
Substituting the new momentum scaling~(\ref{eq:p_new}) into~(\ref{eq:nustar_general}) yields
\begin{equation}
  \nu_* \propto \frac{\bar\nu_D}{\bigl[p_c\,(\bar\nu_D\,\bar\nu_s)^{1/4}\bigr]^4}
  = \frac{1}{p_c^4\;\bar\nu_s}.
\end{equation}
The electron density coefficient $\bar\nu_D$ cancels exactly, and for a given electric field we obtain the relation
\begin{equation}
  \nu_* \propto \frac{1}{\bar\nu_s}.
\end{equation}

Thus, although argon injection increases scattering, it also shifts the critical
momentum to a higher value. Consequently, partial-screening effects from
impurities can drive REs near $p\approx p_\star$ deeper into the banana
regime and validate the bounce-average analysis.

\bibliographystyle{iopart-num}
\bibliography{paper}

@PREAMBLE{
 "\providecommand{\noopsort}[1]{}" 
 # "\providecommand{\singleletter}[1]{#1}%" 
}

@ARTICLE{Rosenbluth1997,
  author  = "M. N. Rosenbluth and S. V. Putvinski",
  title   = "{Theory for avalanche of runaway electrons in tokamaks}",
  journal = "Nucl. Fusion",
  year    = "1997",
  volume  = "37",
  number  = "10",
  pages   = "1355",
}

@ARTICLE{Hoppe2021,
  author  = "M. Hoppe and O. Embreus and T. Fülöp",
  title   = "{DREAM: a fluid-kinetic framework for tokamak disruption runaway electron simulations}",
  journal = "Comput. Phys. Commun.",
  year    = "2021",
  volume  = "268",
  pages   = "108098",
}

@ARTICLE{Wang2021,
  author  = "Wang, Feng and Zhao, Rui and Wang, Zheng-Xiong and Zhang, Yue and Lin, Zhan-Hong and Liu, Shi-Jie and CFETR Team and others",
  title= "{PTC: full and drift particle orbit tracing code for ${\alpha}$ particles in tokamak plasmas}",
  journal = "Chin. Phys. Lett.",
  year    = "2021",
  volume  = "38",
  number  = "5",
  pages   = "055201",
}

@ARTICLE{Liu2021CAE,
  author  = "C. Liu and D. P. Brennan and A. Lvovskiy and others",
  title   = "{Compressional Alfv{\'e}n eigenmodes excited by runaway electrons}",
  journal = "Nucl. Fusion",
  year    = "2021",
  volume  = "61",
  number  = "3",
  pages   = "036011",
}

@ARTICLE{Liu2023,
  author  = "C. Liu and A. Lvovskiy and C. Paz-Soldan and others",
  title   = "{Self-Consistent Simulation of the Excitation of Compressional Alfv{\'e}n Eigenmodes and Runaway Electron Diffusion in Tokamak Disruptions}",
  journal = "Phys. Rev. Lett.",
  year    = "2023",
  volume  = "131",
  number  = "8",
  pages   = "085102",
}

@article{liu_role_2018,
	title = {Role of {Kinetic} {Instability} in {Runaway}-{Electron} {Avalanches} and {Elevated} {Critical} {Electric} {Fields}},
	volume = {120},
	number = {26},
	journal = {Phys. Rev. Lett.},
	author = {Liu, Chang and Hirvijoki, Eero and Fu, Guo-Yong and Brennan, Dylan P. and Bhattacharjee, Amitava and Paz-Soldan, Carlos},
	month = jun,
	year = {2018},
	pages = {265001},
}

@ARTICLE{Lvovskiy2018,
  author  = "A. Lvovskiy and C. Paz-Soldan and N. W. Eidietis and A. D. Molin and X. D. Du and L. Giacomelli and J. L. Herfindal and E. M. Hollmann and L. Martinelli and R. A. Moyer and M. Nocente and D. Rigamonti and D. Shiraki and M. Tardocchi and K. E. Thome",
  title   = "{The role of kinetic instabilities in formation of the runaway electron current after argon injection in DIII-D}",
  journal = "Plasma Phys. Controlled Fusion",
  year    = "2018",
  volume  = "60",
  pages   = "124003",
}

@ARTICLE{Hender2007,
  author  = "T. C. Hender and others",
  title   = "{Progress in the ITER physics basis: chapter 3: MHD stability, operational limits and disruptions}",
  journal = "Nucl. Fusion",
  year    = "2007",
  volume  = "47",
  pages   = "S128",
}

@article{boozer_pivotal_2018,
	title = {Pivotal issues on relativistic electrons in {ITER}},
	volume = {58},
	issn = {0029-5515},
	number = {3},
	journal = {Nucl. Fusion},
	author = {Boozer, Allen H.},
	year = {2018},
	pages = {036006},
}

@ARTICLE{Sokolov1979,
  author  = "A. Yu. Sokolov",
  title   = "{``Multiplication'' of accelerated electrons in a tokamak}",
  journal = "JETP Lett.",
  year    = "1979",
  volume  = "29",
  pages   = "218",
}

@ARTICLE{Dreicer1960,
  author  = "H. Dreicer",
  title   = "{Electron and ion runaway in a fully ionized gas. II}",
  journal = "Phys. Rev.",
  year    = "1960",
  volume  = "117",
  number  = "2",
  pages   = "329",
}

@ARTICLE{Smith2008,
  author  = "H. M. Smith and E. Verwichte",
  title   = "{Hot tail runaway electron generation in tokamak disruptions}",
  journal = "Phys. Plasmas",
  year    = "2008",
  volume  = "15",
  number  = "7",
}

@ARTICLE{Hollmann2011,
  author  = "E. M. Hollmann and P. B. Parks and D. A. Humphreys and others",
  title   = "{Effect of applied toroidal electric field on the growth/decay of plateau-phase runaway electron currents in DIII-D}",
  journal = "Nucl. Fusion",
  year    = "2011",
  volume  = "51",
  number  = "10",
  pages   = "103026",
}

@ARTICLE{Granetz2014,
  author  = "R. S. Granetz and B. Esposito and J. H. Kim and others",
  title   = "{An ITPA joint experiment to study runaway electron generation and suppression}",
  journal = "Phys. Plasmas",
  year    = "2014",
  volume  = "21",
  number  = "7",
}

@ARTICLE{Zhang2021,
  author  = "Y. K. Zhang and R. J. Zhou and L. Q. Hu and others",
  title   = "{Observation of trapped and passing runaway electrons by infrared camera in the east tokamak}",
  journal = "Chin. Phys. B",
  year    = "2021",
  volume  = "30",
  number  = "5",
  pages   = "055206",
}

@ARTICLE{Yang2024,
  author  = "Q. L. Yang and W. Chen and J. Zhang and others",
  title   = "{Observation of high-frequency magnetohydrodynamics instability in HL-3 Ohmic plasmas}",
  journal = "Nucl. Fusion Plasma Phys.",
  year    = "2024",
  volume  = "44",
  number  = "3",
  pages   = "328",
}

@ARTICLE{Chiu1998,
  author  = "S. C. Chiu and M. N. Rosenbluth and R. W. Harvey and others",
  title   = "{Fokker-Planck simulations of knock-on electron runaway avalanche and bursts in tokamaks}",
  journal = "Nucl. Fusion",
  year    = "1998",
  volume  = "38",
  number  = "11",
  pages   = "1711",
}

@article{eriksson2003,
  title={Simulation of runaway electrons during tokamak disruptions},
  author={Eriksson, L-G and Helander, P},
  journal={Computer Physics Communications},
  volume={154},
  number={3},
  pages={175--196},
  year={2003},
  publisher={Elsevier}
}

@ARTICLE{Nilsson2015,
  author  = "E. Nilsson and J. Decker and Y. Peysson and others",
  title   = "{Kinetic modelling of runaway electron avalanches in tokamak plasmas}",
  journal = "Plasma Phys. Controlled Fusion",
  year    = "2015",
  volume  = "57",
  number  = "9",
  pages   = "095006",
}

@ARTICLE{McDevitt2019,
  author  = "C. J. McDevitt and X. Z. Tang",
  title   = "{Runaway electron generation in axisymmetric tokamak geometry}",
  journal = "Europhys. Lett.",
  year    = "2019",
  volume  = "127",
  number  = "4",
  pages   = "45001",
}

@ARTICLE{Finken1990,
  author  = "K. H. Finken and J. G. Watkins and D. Rusbüldt and others",
  title   = "{Observation of infrared synchrotron radiation from tokamak runaway electrons in TEXTOR}",
  journal = "Nucl. Fusion",
  year    = "1990",
  volume  = "30",
  number  = "5",
  pages   = "859",
}

@ARTICLE{Dong2023,
  author  = "S. Dong and R. J. Zhou and Y. K. Zhang and others",
  title   = "{Spatiotemporal analysis of the runaway distribution function based on green function and regularization method}",
  journal = "Plasma Phys. Controlled Fusion",
  year    = "2023",
  volume  = "66",
  number  = "1",
  pages   = "015008",
}

@ARTICLE{Hoppe2022,
  author  = "M. Hoppe and I. Ekmark and E. Berger and others",
  title   = "{Runaway electron generation during tokamak start-up}",
  journal = "J. Plasma Phys.",
  year    = "2022",
  volume  = "88",
  number  = "3",
  pages   = "905880317",
}

@ARTICLE{Hesslow2018,
  author  = "L. Hesslow and O. Embréus and G. J. Wilkie and others",
  title   = "{Effect of partially ionized impurities and radiation on the effective critical electric field for runaway generation}",
  journal = "Plasma Phys. Controlled Fusion",
  year    = "2018",
  volume  = "60",
  number  = "7",
  pages   = "074010",
}

@ARTICLE{Hesslow2019,
  author  = "L. Hesslow and O. Embreus and O. Vallhagen and others",
  title   = "{Influence of massive material injection on avalanche runaway generation during tokamak disruptions}",
  journal = "Nucl. Fusion",
  year    = "2019",
  volume  = "59",
  number  = "8",
  pages   = "084004",
}

@ARTICLE{Vallhagen2020,
  author  = "O. Vallhagen and O. Embreus and I. Pusztai and others",
  title   = "{Runaway dynamics in the DT phase of ITER operations in the presence of massive material injection}",
  journal = "J. Plasma Phys.",
  year    = "2020",
  volume  = "86",
  number  = "4",
  pages   = "475860401",
}

@ARTICLE{Liu2016,
  author  = "J. Liu and Y. Wang and H. Qin",
  title   = "{Collisionless pitch-angle scattering of runaway electrons}",
  journal = "Nucl. Fusion",
  year    = "2016",
  volume  = "56",
  number  = "6",
  pages   = "064002",
}

@ARTICLE{Liu2022,
  author  = "Shijie Liu and Feng Wang and Chang Liu and Di Hu and Kaibang Wu and Jian Liu and Zhengxiong Wang",
  title   = "{Calculation of collisionless pitch-angle scattering of runaway electrons with synchrotron radiation via high-order guiding-centre equation}",
  journal = "J. Plasma Phys.",
  year    = "2022",
  volume  = "88",
  number  = "5",
  pages   = "905880505",
}

@ARTICLE{Hoppe2021-1,
  author  = "M. Hoppe and L. Hesslow and O. Embreus and others",
  title   = "{Spatiotemporal analysis of the runaway distribution function from synchrotron images in an ASDEX Upgrade disruption}",
  journal = "J. Plasma Phys.",
  year    = "2021",
  volume  = "87",
  number  = "1",
  pages   = "855870102",
}

@book{helander2005collisional,
  title={Collisional transport in magnetized plasmas},
  author={Helander, Per and Sigmar, Dieter J},
  volume={4},
  year={2005},
  publisher={Cambridge university press}
}

@article{PhysRevLett.114.155001,
  title = {Theory of Two Threshold Fields for Relativistic Runaway Electrons},
  author = {Aleynikov, Pavel and Breizman, Boris N.},
  journal = {Phys. Rev. Lett.},
  volume = {114},
  issue = {15},
  pages = {155001},
  numpages = {5},
  year = {2015},
  month = {Apr},
  publisher = {American Physical Society},
}

@article{breizman_physics_2019,
	title = {Physics of runaway electrons in tokamaks},
	volume = {59},
	issn = {0029-5515},
	number = {8},
	journal = {Nucl. Fusion},
	author = {Breizman, Boris N. and Aleynikov, Pavel and Hollmann, Eric M. and Lehnen, Michael},
	month = jun,
	year = {2019},
	pages = {083001},
}

@article{stahl_effective_2015,
	title = {Effective {Critical} {Electric} {Field} for {Runaway}-{Electron} {Generation}},
	volume = {114},
	number = {11},
	journal = {Phys. Rev. Lett.},
	author = {Stahl, A. and Hirvijoki, E. and Decker, J. and Embréus, O. and Fülöp, T.},
	month = mar,
	year = {2015},
	pages = {115002},
}

@article{reux_demonstration_2021,
	title = {Demonstration of safe termination of megaampere relativistic electron beams in tokamaks},
	journal = {accepted by Phys. Rev. Lett.},
	publisher = {American Physical Society},
	author = {Reux, Cédric and Paz-Soldan, Carlos and Aleynikov, Pavel and Bandaru, Vinodh and Ficker, Ondrej and {Scott Silburn} and {Matthias Hoelzl} and {Stefan Jachmich} and {Nicholas Eidietis} and Michael Lehnen and Sundaresan Sridhar and {JET contributors}},
	month = feb,
	year = {2021},
}

@article{connor_relativistic_1975,
	title = {Relativistic limitations on runaway electrons},
	volume = {15},
	issn = {0029-5515},
	number = {3},
	journal = {Nucl. Fusion},
	author = {Connor, J. W. and Hastie, R. J.},
	month = jun,
	year = {1975},
	pages = {415},
}

@article{hoppe2021spatiotemporal,
  title={Spatiotemporal analysis of the runaway distribution function from synchrotron images in an ASDEX Upgrade disruption},
  author={Hoppe, M and Hesslow, L and Embreus, O and Unnerfelt, L and Papp, G and Pusztai, I and F{\"u}l{\"o}p, T and Lexell, O and Lunt, T and Macusova, E and others},
  journal={Journal of Plasma Physics},
  volume={87},
  number={1},
  pages={855870102},
  year={2021},
  publisher={Cambridge University Press}
}

@ARTICLE{Celestin2010,
  author  = "S. Celestin and V. P. Pasko",
  title   = "{Soft collisions in relativistic runaway electron avalanches}",
  journal = "J. Phys. D: Appl. Phys.",
  year    = "2010",
  volume  = "43",
  number  = "31",
  pages   = "315206",
  doi     = "10.1088/0022-3727/43/31/315206",
}

@ARTICLE{Lehtinen1999,
  author  = "N. G. Lehtinen and T. F. Bell and U. S. Inan",
  title   = "{Monte Carlo simulation of runaway MeV electron breakdown with application to red sprites and terrestrial gamma ray flashes}",
  journal = "J. Geophys. Res. Space Phys.",
  year    = "1999",
  volume  = "104",
  number  = "A11",
  pages   = "24699--24712",
  doi     = "10.1029/1999JA900335",
}

@ARTICLE{Moller1932,
  author  = "C. M{\o}ller",
  title   = "{Zur Theorie des Durchgangs schneller Elektronen durch Materie}",
  journal = "Ann. Phys.",
  year    = "1932",
  volume  = "406",
  number  = "5",
  pages   = "531--585",
  doi     = "10.1002/andp.19324060506",
}

@ARTICLE{Embreus2018,
  author  = "O. Embr{\'e}us and A. Stahl and T. F{\"u}l{\"o}p",
  title   = "{On the relativistic large-angle electron collision operator for runaway avalanches in plasmas}",
  journal = "J. Plasma Phys.",
  year    = "2018",
  volume  = "84",
  number  = "1",
  pages   = "905840102",
  doi     = "10.1017/S002237781700099X",
}

@ARTICLE{Arnaud2024,
  author  = "J. S. Arnaud and C. J. McDevitt",
  title   = "{The impact of collisionality on the runaway electron avalanche during a tokamak disruption}",
  journal = "Phys. Plasmas",
  year    = "2024",
  volume  = "31",
  number  = "6",
  pages   = "062509",
  doi     = "10.1063/5.0198338",
}

@ARTICLE{Lu2024DoubleTearing,
  author  = {Lu, Xingqiang and Gao, Ge and Ma, Zhiwei and Guo, Wei and Li, Xin},
  title   = {Effect of toroidal mode coupling on explosive dynamics of $m/n=3/1$ double tearing mode},
  journal = {Plasma Science and Technology},
  year    = {2024},
  volume  = {26},
  number  = {10},
  pages   = {104001},
  doi     = {10.1088/2058-6272/ad48cf},
}

@ARTICLE{Ma2025Sawtooth,
  author  = {Ma, Ruirui and Zhao, Chen and Zhou, Yao and Liu, Chang},
  title   = {Numerical study of runaway current impact on sawtooth oscillations in tokamaks},
  journal = {Plasma Science and Technology},
  year    = {2025},
  volume  = {27},
  number  = {3},
  pages   = {035101},
  doi     = {10.1088/2058-6272/ad91e7},
}

@ARTICLE{Li2025ToroidalTorque,
  author  = {Li, Jingwei and Li, Li and Liu, Yueqiang and Liang, Yunfeng and Wang, Yanfei and Tian, Lu and Liu, Zhongqing and Zhong, Fangchuan},
  title   = {Toroidal torques due to $n=1$ magnetic perturbations in {ITER} baseline scenario},
  journal = {Plasma Science and Technology},
  year    = {2025},
  volume  = {27},
  number  = {1},
  pages   = {015104},
  doi     = {10.1088/2058-6272/ad90af},
}

@ARTICLE{Cai2025EHL2,
  author  = {Cai, Jianqing and Liang, Yunfeng and Chen, Zhongyong and Zheng, Wei and Hu, Di and Xue, Lei and Lin, Zhifang and Gu, Xiang and {the EHL-2 Team}},
  title   = {Disruption prediction and mitigation strategies in the {EHL-2} spherical torus},
  journal = {Plasma Science and Technology},
  year    = {2025},
  volume  = {27},
  number  = {2},
  pages   = {024013},
  doi     = {10.1088/2058-6272/adb40b},
}

@ARTICLE{Fer2025,
  author  = {Ferrari, Hugo E. and
             Sun, Youwen and
             He, Kaiyang and
             Farengo, Ricardo and
             Garc{\'i}a-Mart{\'i}nez, Pablo L.},
  title   = {The effect of a radial electric field on the neoclassical tearing mode driven losses of energetic trapped ions},
  journal = {Plasma Science and Technology},
  year    = {2025},
  volume  = {27},
  number  = {6},
  pages   = {065102},
  doi     = {10.1088/2058-6272/adc29b},
}

\end{document}